\documentclass[11pt]{article}

\usepackage[T1]{fontenc}
\usepackage[utf8]{inputenc}
\usepackage[hyphens]{url}
\usepackage{amsmath,amssymb,amsfonts,amsthm,bm,bbm,mathtools}
\usepackage{tikz}
\usetikzlibrary{arrows.meta,positioning,calc}
\usepackage{graphicx,microtype,booktabs,multirow}
\usepackage{array}
\usepackage{libertine}
\usepackage{xcolor}
\usepackage{enumitem}
\usepackage{setspace}
\usepackage[hang,flushmargin]{footmisc}
\usepackage[round,longnamesfirst,authoryear]{natbib}
\usepackage[
  colorlinks=true,
  hyperfootnotes=false,
  linkcolor=blue,
  citecolor=blue,
  urlcolor=blue,
  pdftitle={Ranking Learning Biases under Sequential Sampling},
  pdfauthor={Zihao Li and Tianhao Liu}
]{hyperref}
\usepackage[nameinlink,capitalize]{cleveref}

\usepackage[paperwidth=8.5in,paperheight=11in]{geometry}
\makeatletter
\usepackage{fancyhdr}
\makeatother

\bibpunct{(}{)}{;}{a}{,}{,}

\theoremstyle{plain}
\newtheorem{theorem}{Theorem}
\newtheorem{lemma}{Lemma}
\newtheorem{proposition}{Proposition}
\newtheorem{corollary}{Corollary}
\theoremstyle{definition}

\newtheorem{assumption}{Assumption}
\newtheorem{example}{Example}
\theoremstyle{remark}

\newtheorem*{remark*}{Remark}

\crefname{assumption}{assumption}{assumptions}
\Crefname{assumption}{Assumption}{Assumptions}
\crefname{example}{example}{examples}
\Crefname{example}{Example}{Examples}

\newcommand{\E}{\mathbb E}
\newcommand{\Prob}{\mathbb P}
\newcommand{\R}{\mathbb R}

\newcommand{\KL}[2]{\mathrm D\!\left(#1\middle\|#2\right)}
\newcommand{\Ch}{\mathrm{Ch}}
\newcommand{\Ber}{\operatorname{Ber}}
\newcommand{\Cov}{\operatorname{Cov}}
\newcommand{\hE}{\hat E}
\newcommand{\hF}{\hat F}
\newcommand{\hG}{\hat G}
\newcommand{\hl}{\hat\lambda}
\newcommand{\hS}{\hat S}
\newcommand{\hT}{\hat T}
\newcommand{\ha}{\hat a}
\newcommand{\hp}{\hat p}
\newcommand{\Rfix}{R^{\mathrm{fix}}}
\newcommand{\cA}{\mathcal A}
\newcommand{\cX}{\mathcal X}
\newcommand{\cD}{\mathcal D}

\title{\textbf{Ranking Learning Biases under Sequential Sampling}}
\author{%
  Zihao Li%
  \thanks{%
    Department of Economics, Columbia University;
    \href{mailto:zl3366@columbia.edu}{zl3366@columbia.edu}.
  }%
  \and
  Tianhao Liu%
  \thanks{%
    Cowles Foundation for Research in Economics, Yale University;
    \href{mailto:tianhao.liu@yale.edu}{tianhao.liu@yale.edu}.
  }%
}

\date{December 26, 2026}

\begin{document}

\maketitle

\begin{abstract}
An agent with a misspecified model of signals learns about a state from costly observations and decides when to stop. As the cost per observation vanishes, two quantities govern her welfare loss: an exponent that measures how easily the true signal process leaves her confident in a wrong action, and the rate at which she perceives evidence to accumulate. When the exponent is below one, mistakes dominate the loss; otherwise the loss consists of sampling costs and is of a smaller order. Overreaction, overprecision, and neglected positive correlation between reports put the exponent below one, whereas underreaction and underprecision prolong sampling by a constant factor. These comparisons hold at small costs, which can lie many orders of magnitude below the loss from a mistake. The ranking differs when the number of observations is given, and an agent whose exponent is below one does better when it is set for her.
\end{abstract}

\section{Introduction}\label{sec:introduction}

Decision makers often choose how much information to acquire before they act. A physician orders tests until she is confident of a diagnosis, an investor examines a firm until she is ready to buy or to pass, and a manager runs a trial until she is ready to adopt a product or to abandon it. In each case the decision maker weighs the cost of another observation against her remaining doubt, and her doubt depends on how she interprets what she has seen.

Experimental evidence shows that people interpret signals with systematic biases: they overreact or underreact to signals, neglect the correlation among their sources, and misjudge the precision of their information \citep{Benjamin2019}. When the decision maker chooses when to stop, such a bias affects her welfare in two ways. It changes the action that she takes after a given sample, and it changes the sample that she acquires. An agent who believes that her evidence is stronger than it is stops early, and an agent who believes that it is weaker pays for observations that she does not need.

This paper studies the welfare of an agent with a learning bias who decides when to stop. The agent has a misspecified model of how signals are generated. Each observation is costly. After each observation, she stops and takes an action if this is optimal under her model, and continues otherwise. We evaluate her welfare under the true signal process, net of the cost of her observations, and we characterize her welfare loss, relative to an agent who knows the state, as the cost per observation vanishes. One bias is more harmful than another if it yields a larger loss at every sufficiently small cost.

Our main result shows that the loss is determined by two quantities. The first is an exponent. Because the agent stops only when she is nearly certain which action is optimal, she makes a mistake when the observations make her nearly certain of a wrong action. The probability of this event vanishes as a power of the cost, and the exponent depends jointly on how unlikely misleading samples are under the true process and on how strongly the agent reacts to them. We call it the false-confidence exponent. The second quantity is the rate at which the agent perceives evidence for the optimal action to accumulate, which determines how long she samples.

When the exponent is at least one, mistakes are negligible, and the loss is a constant multiple of the loss of a correctly specified agent, with a factor determined by the perceived evidence rates. When the exponent is below one, mistakes dominate, and the loss vanishes more slowly than under any bias of the first kind. A correctly specified agent has an exponent of exactly one, so she is at the boundary between the two cases. A test separates them: with two states, the exponent is at least one if and only if, under the true process, the agent's perceived likelihood ratio of the wrong state against the true state has a mean of at most one.

The loss is therefore not symmetric in the direction of a bias. Consider an agent who distorts every likelihood ratio by a common power \citep{PhillipsEdwards1966}. If the power is below one, she underreacts to every signal and samples longer than a correctly specified agent would, and her loss is larger by a constant factor. If the power is above one, she overreacts, stops when her evidence is weaker than she believes, and has an exponent below one. Hence the loss from an overreaction is of a larger order than the loss from an underreaction, whatever the sizes of the two biases. The cost at which this difference shows depends on their sizes: the closer the exponent is to one, the smaller the cost must be. With a binary signal that is correct with probability four fifths, an agent who doubles every log-likelihood ratio does worse than an agent who halves it at every cost below about two thousandths of the loss from a mistake. An agent who overreacts by ten percent does worse than an agent who reacts at one fifth of the correct strength only at costs more than thirty orders of magnitude below that loss.

The asymmetry also identifies a correction. An agent who scales her perceived evidence by her own exponent has an exponent of one, and no other scaling gives her a smaller loss.

\paragraph{Illustrative example.}
An agent chooses between two actions, each optimal in one of two equally likely states. Each observation consists of two reports, and each report is correct with probability three quarters. Half of the time the second report repeats the first; otherwise the two reports are independent. One agent neglects the correlation and treats the reports as independent. Another agent ignores the second report. Both pay the same cost for each observation. The agent who neglects the correlation uses more information, and she perceives evidence to accumulate twice as fast as the other agent. When the two reports agree, however, she multiplies her odds by nine, whereas the correct factor is about four, so she stops when her evidence is weaker than she believes. If a mistake costs one and an observation costs one ten-thousandth, her loss is 2.3 times that of the agent who ignores the second report, and the ratio grows without bound as the cost vanishes. The comparison is a statement about small costs. If an observation costs one hundredth, the two losses differ by one percent, and with weaker correlation the agent who uses both reports can do better at costs that are smaller by several orders of magnitude.

We apply the main result in three settings. The first is correlation neglect, as in the example. An agent who neglects the correlation between two reports does better at small costs than an agent who ignores one report if and only if, in each state, the likelihood ratios of the two reports are not positively correlated; her loss is then about half of the other agent's. A correction restores the value of the second report. An agent who counts each of the two reports at half weight does as well as the agent who ignores one, whatever the correlation, and the best discount does strictly better. These comparisons take the second report as free. Suppose instead that each report has its own price and that the likelihood ratios of the two reports are positively correlated in some state. Then the agent who buys single reports does better at small costs than the agent who buys pairs and neglects their correlation, with or without a discount.

The second setting is the misperception of precision. With a binary signal, an agent is underprecise if her perceived probabilities of a success in the two states lie between the true ones, and overprecise if the true ones lie between hers. Every underprecise agent outperforms, at sufficiently small costs, every overprecise agent, however small the bias of the second agent and however large the bias of the first. The underprecise agent is protected because in each state she does not understate the probability of the signal that points to the other state. An agent who perceives a less informative signal in another way need not have this property.

The third setting is uncertainty about the signal structure. Suppose that the agent entertains several signal structures and that the true one is among them. Her exponent is then at least one, so mistakes do not dominate her loss at small costs. The cost of her uncertainty is a lower evidence rate, determined by the structure closest to the truth under which another action is optimal. Such an agent outperforms, at sufficiently small costs, every agent who is certain of a wrong structure and whose exponent is below one. The costs at which she does better depend on her evidence rate and on the exponent of the other agent. In one example she does better at a cost of one ten-thousandth of the loss from a mistake, and in another only at costs more than thirteen orders of magnitude below that loss.

An agent whose exponent is below one does better at small costs when the number of her observations is set for her, at the same cost per observation. With two states and the best such number, the loss is of the order of the sampling costs, and it is smaller the faster mistakes vanish in a large sample of a given size. In the illustrative example, at a cost of one ten-thousandth, the agent who neglects the correlation loses 40 times the cost when she decides when to stop and 34 times the cost with the best number of observations, which is 29. An agent whose exponent is at least one can do better either way. The agent who ignores the second report loses 18 times the cost when she decides when to stop and 42 times the cost with the best number set for her. An agent who underreacts strongly enough samples so long that she does better with a number set for her.

\subsection{Related literature}\label{sec:literature}

Our paper is closest to \citet{FII2024}, who compare the welfare of biased agents across decision problems when the agent observes a given number of signals. With many signals, a bias is less harmful the larger its learning efficiency index, the exponential rate at which the loss from mistakes vanishes. Biases that distort every likelihood ratio by a common power attain the index of a correctly specified agent, whatever the power; an agent who neglects the correlation between two sources has a larger index than an agent who ignores one of them; and an agent who is uncertain about the signal structure can have a smaller index than an agent who is certain of a wrong one. When the agent decides when to stop, the strength of the evidence that she perceives determines her sample. The power then matters, the agent who neglects correlation can do worse than the agent who ignores a source, and the uncertain agent does better than every agent who is certain of a wrong structure and has an exponent below one. \Cref{sec:fixed} compares the two rankings.

The agent's problem is the sequential sampling problem of \citet{ABG1949}. For two actions, \citet{Chernoff1959} derives the first-order expansion of the loss at small costs, and \citet{KieferSacks1963} extend the analysis to several actions. The coefficient of this expansion depends on Kullback--Leibler divergences, whereas the ranking of experiments in a large fixed sample depends on the index of \citet{MS2002}, and \citet{LiLiu2026} use this difference to rank experiments under sequential sampling. In these papers the agent is correctly specified. We hold the experiment fixed and rank perceived experiments. Our characterization evaluates the policy that is optimal under one experiment when the observations come from another, and the false-confidence exponent equals one under correct specification. With two states and two actions, the agent's policy is a sequential probability ratio test \citep{Wald1945} that uses the perceived distributions. \citet{BG2022} study the error probabilities and the expected sample size of such a test when the data come from other distributions. In their paper the thresholds of the test are given. In our model the agent chooses her stopping policy, there are finitely many states and actions, and the object is her welfare loss. The test for an exponent of at least one requires a perceived likelihood ratio to have a mean of at most one under the true process. This property defines the e-variables of \citet{GdHK2024}; see also \citet{SSVV2011} and \citet{RGVS2023} on test martingales and on inference under optional stopping.

A large literature studies the long-run beliefs and actions of agents with misspecified models, among others \citet{Berk1966}, \citet{EspondaPouzo2016}, \citet{HKS2018}, \citet{FLS2021}, \citet{BohrenHauser2021}, and \citet{FII2023}. We assume that the agent learns the optimal action in the long run and study the welfare loss that she incurs at small costs. Our criterion for an exponent of at least one makes a product of perceived likelihood ratios a supermartingale under the true process. \citet{FII2023} base their analysis of belief convergence on a prediction accuracy order over models that partially restores martingale arguments under misspecification. Closer to our question, \citet{FMN2024} study a principal who delegates learning to an agent who overestimates the precision of her information and show that the principal may prefer the agent to commit to the duration of learning in advance. In our model, an agent whose exponent is below one does better at small costs when the number of observations is set for her (\Cref{subsec:imposed}). \citet{He2022} studies agents who misperceive the correlation between successive draws in an optimal-stopping problem. \citet{ACM2024} study sequential sampling by an ambiguity-averse decision maker, who may sample too long or stop too early. Our cautious agent is a Bayesian with a prior over signal structures, and at small costs she samples at least as long as an agent who knows the structure.

The biases in our applications are documented in experiments: conservatism in updating by \citet{PhillipsEdwards1966}, correlation neglect by \citet{EnkeZimmermann2019}, and overprecision, as defined by \citet{MooreHealy2008}. \citet{Benjamin2019} surveys this evidence. \citet{ALT2025} find that people overinfer from weak signals and underinfer from strong ones, so the distortion need not be a common power; with two states, the test of \Cref{sec:reaction} determines the regime for any distortion.

The paper is organized as follows. \Cref{sec:model} presents the model and an example. \Cref{sec:welfare} characterizes the welfare loss. \Cref{sec:reaction} studies underreaction and overreaction. \Cref{sec:cn,sec:precision,sec:caution} study correlation neglect, the misperception of precision, and uncertainty about the signal structure. \Cref{sec:fixed} compares the ranking of biases with the ranking for a fixed sample size, and the agent's own stopping with the best fixed sample size. \Cref{sec:conclusion} concludes. All proofs are in the Appendix, and the Online Appendix contains further results.
\section{Model}\label{sec:model}

\subsection{Setting}\label{subsec:setting}

A state $i\in\Theta$ is drawn from a prior $\mu$ with full support on a finite set $\Theta$ with $K\ge2$ elements. An \emph{experiment} $E=(E_i)_{i\in\Theta}$ assigns to each state $i$ a distribution $E_i$ with full support on a finite signal space $\cX$. In state $i$, the observations $X_1,X_2,\ldots$ are drawn independently from $E_i$. We call $E$ the \emph{true experiment} and write $\Prob_i$ and $\E_i$ for probability and expectation in state $i$.

An agent knows the prior but believes that the observations are generated by a \emph{perceived experiment} $\hE=(\hE_i)_{i\in\Theta}$, whose distributions also have full support on $\cX$. The agent is \emph{correctly specified} if $\hE=E$. Otherwise she has a \emph{learning bias}. After $n$ observations, the agent assigns to each state $j$ the probability
\begin{equation}\label{eq:posterior}
 \pi_n(j):=\frac{\mu_j\prod_{t=1}^n\hE_j(X_t)}{\sum_{k\in\Theta}\mu_k\prod_{t=1}^n\hE_k(X_t)}.
\end{equation}

A decision problem $\cD=(\mu,\cA,u)$ consists of the prior, a finite set of actions $\cA$, and a payoff function $u:\cA\times\Theta\to\R$. Each state $i$ has a unique optimal action $a_i$, and $a_i\ne a_j$ for some states $i$ and $j$. We write $\cA^*:=\{a_i:i\in\Theta\}$, and for $a\in\cA^*$ we call $\Theta_a:=\{i\in\Theta:a_i=a\}$ the \emph{cell} of action $a$. The loss of action $a$ in state $i$ is $\ell(a,i):=u(a_i,i)-u(a,i)$. We assume that $\hE_i\ne\hE_j$ whenever $a_i\ne a_j$, so that the agent can distinguish states with different optimal actions.

\paragraph{Sequential sampling.}
Each observation costs $c>0$. Before the first observation and after each one, the agent either stops and takes an action or pays $c$ for another observation. A \emph{stopping policy} $(T,a)$ consists of a stopping time $T$ with respect to the observations and an action $a$ that depends on $X_1,\ldots,X_T$. The agent evaluates a policy by $\sum_i\mu_i\hat\E_i[u(a,i)-cT]$, where $\hat\E_i$ is the expectation when the observations are drawn independently from $\hE_i$. She uses a policy $(\hT_c,\ha_c)$ that maximizes this perceived payoff and stops the first time at which stopping is optimal.\footnote{Such a policy exists by \Cref{lem:dp} in \Cref{app:prelim}. Ties among actions at the stopping time are broken arbitrarily.}

The agent's \emph{welfare} is her expected payoff under the true experiment,
\[
 W_c(\hE):=\sum_{i\in\Theta}\mu_i\,\E_i\bigl[u(\ha_c,i)-c\,\hT_c\bigr].
\]
An agent who knows the state obtains $V^*:=\sum_i\mu_iu(a_i,i)$. The agent's \emph{loss} is
\begin{equation}\label{eq:loss}
 R_c(\hE):=V^*-W_c(\hE)=\sum_{i\in\Theta}\mu_i\Bigl(c\,\E_i\hT_c+\E_i\,\ell(\ha_c,i)\Bigr),
\end{equation}
the sum of her expected sampling costs and her expected loss from mistakes. We fix the true experiment and the decision problem and study the loss as $c\to0$. One bias is \emph{more harmful} than another if it yields a larger loss for every sufficiently small $c$.

\subsection{Perceived evidence and action consistency}\label{subsec:evidence}

For distributions $\nu$ and $\nu'$ on $\cX$, where $\nu'$ has full support, $\KL{\nu}{\nu'}:=\sum_x\nu(x)\log(\nu(x)/\nu'(x))$ is the Kullback--Leibler (KL) divergence of $\nu$ from $\nu'$, and $I_{ij}(E):=\KL{E_i}{E_j}$. For states $j$ and $k$, let
\[
 \hl_{jk}(x):=\log\frac{\hE_j(x)}{\hE_k(x)},\qquad \hS_{jk}(n):=\sum_{t=1}^n\hl_{jk}(X_t).
\]
The agent perceives $\hS_{jk}(n)$ as the evidence that the first $n$ observations provide for state $j$ against state $k$: by \eqref{eq:posterior}, her posterior odds are $\pi_n(j)/\pi_n(k)=(\mu_j/\mu_k)e^{\hS_{jk}(n)}$. We write $\lambda_{jk}:=\log(E_j/E_k)$ for the true counterpart of $\hl_{jk}$.

For a distribution $\nu$ on $\cX$ and an action $a\in\cA^*$, define
\begin{equation}\label{eq:gap}
 \Gamma_a(\nu):=\min_{k\notin\Theta_a}\KL{\nu}{\hE_k}-\min_{j\in\Theta_a}\KL{\nu}{\hE_j}.
\end{equation}
If the empirical distribution of the observations is $\nu$, the perceived evidence for the best-fitting state in the cell of $a$ against the best-fitting state outside it grows at rate $\Gamma_a(\nu)$ per observation. In state $i$ the empirical distribution converges to $E_i$, and we call
\[
 \delta_i:=\Gamma_{a_i}(E_i)
\]
the agent's \emph{evidence rate} in state $i$.

\begin{assumption}[Action consistency]\label{ass:consistency}
The evidence rate $\delta_i$ is positive in every state $i$.
\end{assumption}

Under \Cref{ass:consistency}, the agent's belief concentrates on the cell of the optimal action in every state, so with enough observations she takes the optimal action. The assumption allows the perceived distribution that fits $E_i$ best to belong to a state other than $i$, as long as that state has the same optimal action. A correctly specified agent satisfies the assumption, with $\delta_i=\min_{k\notin\Theta_{a_i}}I_{ik}(E)$. \Cref{ass:consistency} is the same assumption as in \citet{FII2024}, for the partition of the states into cells.

\subsection{An example}\label{subsec:example}

The state is $0$ or $1$ with equal probabilities, the agent chooses between two actions, each optimal in one state, and a wrong action costs one. Each observation is a pair of reports. Each report is correct with probability $3/4$. With probability $1/2$ the second report repeats the first, and otherwise the two reports are independent conditional on the state.

We compare two agents. One has correlation neglect: she treats the two reports as independent. The other uses one report: she ignores the second report and updates correctly on the first. Both pay $c$ for each pair. The agent with correlation neglect uses more information, and she perceives evidence to accumulate twice as fast as the agent who uses one report. When the two reports agree, however, she multiplies her odds by $9$, whereas the correct factor is $21/5$. She therefore stops after about half as many net agreeing pairs as the net number of reports that the other agent requires, and when she stops her evidence is weaker than she believes. \Cref{tab:example} reports the stopping boundaries and the losses of the two agents and of a correctly specified agent, who uses both reports and knows their joint distribution. The losses are exact (\Cref{lem:boundary}).

\begin{table}[ht]
\centering
\begin{tabular}{@{}cccccccc@{}}
\toprule
 & \multicolumn{3}{c}{Stopping boundary} & \multicolumn{3}{c}{Loss divided by $c$} & \\
\cmidrule(lr){2-4}\cmidrule(lr){5-7}
$c$ & One report & Neglect & Correct & One report & Neglect & Correct & Ratio\\
\midrule
$10^{-2}$ & 4 & 2 & 3 & 9.02 & 8.94 & 7.17 & 0.99\\
$10^{-3}$ & 6 & 3 & 5 & 13.34 & 19.16 & 10.75 & 1.44\\
$10^{-4}$ & 8 & 4 & 6 & 17.52 & 39.98 & 13.82 & 2.28\\
$10^{-6}$ & 12 & 6 & 9 & 25.88 & 194.14 & 20.46 & 7.50\\
$10^{-8}$ & 16 & 9 & 13 & 34.32 & 263.90 & 26.79 & 7.69\\
\bottomrule
\end{tabular}
\caption{Two correlated reports. The columns are for the agent who uses one report, the agent with correlation neglect, and a correctly specified agent who uses both reports. Each agent stops when her count for one state exceeds her count for the other by the boundary; the agent who uses one report counts reports, and the other two agents count agreeing pairs. The last column is the loss of the agent with correlation neglect divided by the loss of the agent who uses one report.}
\label{tab:example}
\end{table}

At $c=10^{-2}$ the losses of the two biased agents differ by one percent. At smaller costs the agent with correlation neglect does worse, and the ratio of the two losses grows without bound as $c\to0$: her probability of a mistake is of order $c^{0.65}$, whereas the loss of the agent who uses one report is of order $c\log(1/c)$. The loss of the agent who uses one report exceeds the loss of the correctly specified agent by about one quarter at every cost in the table.
\section{Welfare under Sequential Sampling}\label{sec:welfare}

This section characterizes the loss $R_c(\hE)$ as $c\to0$. \Cref{subsec:confidence} shows that the agent stops when the probability that she assigns to a mistake is of order $c$. \Cref{subsec:false} gives the probability that the observations bring her to this confidence in a wrong action, and \Cref{subsec:theorem} combines the two results with the time that her belief takes to reach it. \Cref{subsec:criterion} characterizes the two cases of the main result and the effect of a correction of the agent's confidence.

\subsection{Stopping confidence}\label{subsec:confidence}

The following lemma bounds the confidence at which the agent stops.

\begin{lemma}[Stopping confidence]\label{lem:confidence}
There are constants $0<\alpha_1\le\alpha_2$, which depend only on $\hE$ and $\cD$, such that the following hold for every sufficiently small $c$ and every belief $\pi$.
\begin{enumerate}[label=\textup{(\roman*)}]
\item\label{it:conf-stop} If $\pi(\Theta_a)\ge1-\alpha_1c$ for some $a\in\cA^*$, the agent stops and takes action $a$.
\item\label{it:conf-need} If the agent stops, she takes an action $a\in\cA^*$ with $\pi(\Theta_a)\ge1-\alpha_2c$.
\end{enumerate}
\end{lemma}

\Cref{lem:confidence} does not require \Cref{ass:consistency}. The agent stops when the probability that she assigns to a mistake is of order $c$: at a larger probability another observation is worth its cost, and at a smaller one it is not. The perceived experiment affects the stopping confidence only through the constants. Hence two agents with different biases stop at the same level of confidence, up to a constant factor, and differ in how the observations move their beliefs to that level.

\subsection{False confidence}\label{subsec:false}

Fix a state $i$ and a wrong action $a\in\cA^*\setminus\{a_i\}$. Under \Cref{ass:consistency}, $\Gamma_a(E_i)<0$: in state $i$ the perceived evidence moves against the cell of $a$ on average. The agent becomes confident of $a$ only if the empirical distribution of the observations is some $\nu$ with $\Gamma_a(\nu)>0$. Define the \emph{false-confidence exponent} of action $a$ in state $i$ by
\begin{equation}\label{eq:exponent}
 \beta_i(a):=\min_{\nu:\,\Gamma_a(\nu)>0}\frac{\KL{\nu}{E_i}}{\Gamma_a(\nu)}.
\end{equation}
The minimum is attained, and $\beta_i(a)$ is positive and finite (\Cref{lem:dual} in \Cref{app:welfare}). Let $p_{ia}(\varepsilon)$ be the probability in state $i$ that $\pi_n(\Theta_a)\ge1-\varepsilon$ for some $n\ge0$. The next result shows that this probability vanishes as a power of $\varepsilon$, with the exponent $\beta_i(a)$.

\begin{proposition}[False confidence]\label{prop:false}
Let $i$ be a state and $a\in\cA^*$ an action with $\Gamma_a(E_i)<0$. Then
\[
 \lim_{\varepsilon\to0}\frac{\log p_{ia}(\varepsilon)}{\log\varepsilon}=\beta_i(a).
\]
\end{proposition}

A sample with empirical distribution $\nu$ raises the perceived evidence for $a$ at rate $\Gamma_a(\nu)$, so it takes about $\log(1/\varepsilon)/\Gamma_a(\nu)$ observations to bring the agent's confidence in $a$ to $1-\varepsilon$. In state $i$ such a sample has probability of order $e^{-n\KL{\nu}{E_i}}$ after $n$ observations. Hence the probability that such samples make her confident of $a$ is of order $\varepsilon^{\KL{\nu}{E_i}/\Gamma_a(\nu)}$, and the exponent $\beta_i(a)$ is the smallest of these powers. The exponent is small when misleading samples are likely under the true experiment or when the agent reacts strongly to them.

\subsection{The welfare theorem}\label{subsec:theorem}

Under \Cref{ass:consistency}, let
\[
 \beta:=\min_{i\in\Theta}\ \min_{a\in\cA^*\setminus\{a_i\}}\beta_i(a),\qquad H:=\sum_{i\in\Theta}\frac{\mu_i}{\delta_i}.
\]
We call $\beta$ the false-confidence exponent and $H$ the \emph{sampling coefficient} of the agent, and write $\beta(\hE)$, $H(\hE)$, and $\delta_i(\hE)$ when we compare agents.

\begin{theorem}[Welfare under sequential sampling]\label{thm:welfare}
Suppose that \Cref{ass:consistency} holds. As $c\to0$,
\begin{equation}\label{eq:welfare}
 R_c(\hE)=
 \begin{cases}
 c^{\beta+o(1)} & \text{if }\beta<1,\\[2pt]
 H\,c\log(1/c)\bigl(1+o(1)\bigr) & \text{if }\beta\ge1.
 \end{cases}
\end{equation}
\end{theorem}

The loss has two parts, which \Cref{lem:components} in \Cref{app:welfare} states for each state. The agent samples until her confidence reaches the level of \Cref{lem:confidence}, which requires perceived evidence of about $\log(1/c)$. In state $i$ this evidence accumulates at rate $\delta_i$, so $\E_i\hT_c=(\log(1/c)/\delta_i)(1+o(1))$ and her sampling costs are about $c\log(1/c)/\delta_i$. She takes a wrong action $a$ when the observations lead her to stop in the cell of $a$. By \Cref{prop:false}, $\Prob_i(\ha_c=a)=c^{\beta_i(a)+o(1)}$, and this probability is at most a constant multiple of $c^{\beta_i(a)}$.

We say that the agent is in the \emph{sampling regime} if $\beta\ge1$ and in the \emph{mistake regime} if $\beta<1$. In the sampling regime, mistakes cost at most a constant multiple of $c$ and the loss is determined by sampling costs. A bias then changes the loss by a constant factor, through the evidence rates. In the mistake regime, the loss from mistakes vanishes more slowly than the sampling costs of any agent, and the loss is determined by the wrong action that the agent is most easily led to take.

\Cref{thm:welfare} ranks biases as follows.

\begin{corollary}[Ranking biases]\label{cor:ranking}
Let $\hF$ and $\hG$ be perceived experiments that satisfy \Cref{ass:consistency}.
\begin{enumerate}[label=\textup{(\roman*)}]
\item\label{it:rank-exp} If $\min\{1,\beta(\hF)\}>\min\{1,\beta(\hG)\}$, then $R_c(\hF)/R_c(\hG)\to0$ as $c\to0$.
\item\label{it:rank-coef} If $\beta(\hF)\ge1$ and $\beta(\hG)\ge1$, then $R_c(\hF)/R_c(\hG)\to H(\hF)/H(\hG)$ as $c\to0$.
\end{enumerate}
\end{corollary}

An agent in the mistake regime does worse at small costs than every agent in the sampling regime, however slowly the latter accumulates evidence. Among agents in the sampling regime, the one with the smaller sampling coefficient does better. Because $H=\sum_i\mu_i/\delta_i$, one agent has a smaller sampling coefficient than another for every prior with full support if and only if her evidence rate is at least as large in every state and larger in some state. The exponents and the evidence rates depend on the decision problem only through the cells $\Theta_a$. Hence the regime of an agent is the same in all decision problems with the same cells, and the ranking of two agents in the sampling regime depends on the decision problem only through the cells and the prior. \Cref{prop:cuts} in the Online Appendix characterizes the biases that are in the sampling regime in every decision problem.

\subsection{The two regimes and recalibration}\label{subsec:criterion}

The next result gives a test for the sampling regime that involves only expectations of perceived likelihood ratios under the true experiment.

\begin{proposition}[Criterion for the sampling regime]\label{prop:criterion}
Suppose that \Cref{ass:consistency} holds. Then $\beta\ge1$ if and only if, for every state $i$, every action $a\in\cA^*\setminus\{a_i\}$, and every state $j\in\Theta_a$, there are weights $\omega_k\ge0$, $k\notin\Theta_a$, with $\sum_k\omega_k=1$ and
\begin{equation}\label{eq:criterion}
 \E_i\biggl[\frac{\hE_j(X_1)}{\prod_{k\notin\Theta_a}\hE_k(X_1)^{\omega_k}}\biggr]\le1.
\end{equation}
\end{proposition}

With two states and two actions, the criterion is $\E_i[\hE_j(X_1)/\hE_i(X_1)]\le1$ for $j\ne i$: under the true experiment, the perceived likelihood ratio of the wrong state against the true state has mean at most one. The product of these ratios over the observations is then a supermartingale, so the probability that it ever reaches a level of order $1/c$ is at most a multiple of $c$. With more states, the criterion holds if for all states $i$ and $j$ with $a_j\ne a_i$ there is a state $k\in\Theta_{a_i}$ with $\E_i[\hE_j(X_1)/\hE_k(X_1)]\le1$, because the weights can put probability one on $k$.

Under correct specification, the likelihood ratio of every state against the true state has mean one, so the criterion holds with equality.

\begin{corollary}[Correct specification]\label{cor:correct}
A correctly specified agent has $\beta=1$, and her loss is $R_c(E)=H(E)\,c\log(1/c)(1+o(1))$ as $c\to0$, where $H(E)=\sum_i\mu_i/\min_{k\notin\Theta_{a_i}}I_{ik}(E)$.
\end{corollary}

A correctly specified agent is at the boundary between the two regimes. A bias that lowers her exponent puts the agent in the mistake regime, whatever its effect on her evidence rates. A bias that does not lower it multiplies the loss by $H(\hE)/H(E)$ to first order.

The criterion suggests a correction. Suppose that the agent, or an adviser who knows her bias, multiplies every perceived log-likelihood ratio by a constant $\tau>0$. The \emph{recalibrated} agent forms beliefs $\pi^\tau_n(j)\propto\mu_j\prod_{t\le n}\hE_j(X_t)^\tau$ and uses a stopping policy that satisfies the two parts of \Cref{lem:confidence} for these beliefs, for some constants $\alpha_1$ and $\alpha_2$.\footnote{An example is the policy that stops the first time the expected loss of the best action under $\pi^\tau_n$ is at most $c$. With two states, the recalibrated beliefs are those of an agent with some perceived experiment; with more states they need not be (\Cref{prop:implement} in the Online Appendix).} She perceives the evidence $\tau\hl_{jk}$ in place of $\hl_{jk}$, so $\tau\delta_i$, $\beta_i(a)/\tau$, and $H/\tau$ take the place of $\delta_i$, $\beta_i(a)$, and $H$.

\begin{proposition}[Recalibration]\label{prop:scale}
Suppose that \Cref{ass:consistency} holds, and let $\tau>0$. As $c\to0$, the loss of the recalibrated agent is $(H/\tau)\,c\log(1/c)(1+o(1))$ if $\tau\le\beta$ and $c^{\beta/\tau+o(1)}$ if $\tau>\beta$.
\end{proposition}

A larger multiplier makes the agent reach her stopping confidence sooner and makes her easier to mislead. The multiplier $\tau=\beta$ is the largest one that keeps her in the sampling regime, and it gives the smallest loss among all multipliers, $(H/\beta)\,c\log(1/c)(1+o(1))$. An agent in the mistake regime gains from discounting evidence by her own exponent, and an agent with $\beta>1$ gains from amplifying it. The best multiplier depends on the true experiment through the exponent, so the perceived experiment alone does not determine it.
\section{Underreaction and Overreaction}\label{sec:reaction}

With two states, the false-confidence exponent is the root of an equation, and an agent who distorts every log-likelihood ratio by a common power is in the sampling regime if and only if the power is at most one. Throughout the section $\Theta=\{0,1\}$, the two states have different optimal actions, and \Cref{ass:consistency} holds. For a state $i$ we write $j$ for the other state, so that $\delta_i=\E_i\hl_{ij}(X_1)$.

\subsection{The exponent with two states}\label{subsec:roots}

For each state $i$, let
\[
 \psi_i(s):=\log\E_i\bigl[e^{s\hl_{ji}(X_1)}\bigr],\qquad s\ge0,
\]
be the log moment generating function, under the true experiment, of the perceived evidence against the true state. The perceived evidence $\hl_{ji}$ takes positive and negative values, so $\psi_i$ is strictly convex and unbounded above, with $\psi_i(0)=0$ and $\psi_i'(0)=-\delta_i<0$. Hence $\psi_i$ has a unique positive root, which we denote by $\beta_i$. For functions $f$ and $g$ of $c$, we write $f\asymp g$ if $f/g$ is bounded and bounded away from zero as $c\to0$. The next result relates the root to the probability of a mistake.

\begin{proposition}[Two states]\label{prop:roots}
In each state $i$, the false-confidence exponent of the wrong action is $\beta_i$, and $\Prob_i(\ha_c\ne a_i)\asymp c^{\beta_i}$.
\end{proposition}

With two states, the probability of a mistake is thus determined up to a constant factor, and $R_c(\hE)\asymp c\log(1/c)+c^{\beta_0}+c^{\beta_1}$. The agent's exponent is $\beta=\min\{\beta_0,\beta_1\}$. Because $\psi_i$ is negative between zero and its root and positive beyond it, the sign of $\psi_i(1)$ gives the test
\begin{equation}\label{eq:test}
 \beta_i\ge1\quad\text{if and only if}\quad\E_i\bigl[\hE_j(X_1)/\hE_i(X_1)\bigr]\le1,
\end{equation}
which is the criterion of \Cref{prop:criterion}, and $\beta_i=1$ if and only if the mean equals one. The slope of $\psi_i$ at zero determines the agent's sampling costs in state $i$, and its root determines her probability of a mistake.

The order of the loss also shows when the two regimes differ at a given cost. If the constant factors are ignored, the mistake term $c^{\beta}$ exceeds the sampling term $c\log(1/c)$ if and only if $(1-\beta)\log(1/c)>\log\log(1/c)$. At $c=10^{-4}$ this requires $\beta<0.76$, and at $c=10^{-12}$ it requires $\beta<0.88$. An exponent slightly below one therefore changes the order of the loss only at much smaller costs.

\subsection{A common power}\label{subsec:power}

Suppose that the agent distorts every log-likelihood ratio by the same power \citep{PhillipsEdwards1966}: $\hl_{10}=\gamma\lambda_{10}$ for some $\gamma>0$. We call such a perceived experiment a \emph{Phillips--Edwards bias} with power $\gamma$, an \emph{overreaction} if $\gamma>1$ and an \emph{underreaction} if $\gamma<1$.\footnote{The name is from \citet{FII2024}. With two states, a perceived experiment with this property exists for every $\gamma$ (\Cref{prop:implement} in the Online Appendix).} A common power arises, for example, when signals are Gaussian with a common variance and the agent misperceives the variance: she then multiplies every log-likelihood ratio by the ratio of the true variance to the perceived one. Our model has finite signals and does not cover this example. For an agent with a Phillips--Edwards bias, the definitions give $\delta_i=\gamma I_{ij}(E)$ and $\beta_i=1/\gamma$ in each state. By \Cref{cor:correct}, the sampling coefficient of a correctly specified agent is $H(E)=\mu_0/I_{01}(E)+\mu_1/I_{10}(E)$. The next theorem gives the loss of an agent with a Phillips--Edwards bias.

\begin{theorem}[Underreaction and overreaction]\label{thm:power}
Let $\hE$ be a Phillips--Edwards bias with power $\gamma$. If $\gamma\le1$, then $R_c(\hE)=(H(E)/\gamma)\,c\log(1/c)(1+o(1))$. If $\gamma>1$, then $R_c(\hE)\asymp c^{1/\gamma}$.
\end{theorem}

The loss is not symmetric in the direction of the bias. An agent who underreacts stops later than a correctly specified agent would, which multiplies her sampling costs by $1/\gamma$ and leaves her in the sampling regime. An agent who overreacts believes that she has reached the confidence at which stopping is optimal when the true evidence is only a fraction $1/\gamma$ of what she perceives, and her probability of a mistake is of order $c^{1/\gamma}$ instead of $c$. Hence the loss from every overreaction is of a larger order than the loss from every underreaction.

The cost below which an overreacting agent does worse depends on the two powers. Suppose that each observation is a binary signal that matches the state with probability $0.8$, the states are equally likely, and a wrong action costs one. An agent with power $2$ does worse than an agent with power $1/2$ at every cost below about $0.002$, and at $c=10^{-4}$ her loss is $2.5$ times as large. An agent with power $1.1$ does worse than an agent with power $0.2$ only at costs below about $10^{-31}$. At $c=10^{-4}$ her loss exceeds the loss of a correctly specified agent by one percent, and the loss of the agent with power $0.2$ is $2.9$ times the loss of a correctly specified agent. These losses are exact (\Cref{lem:boundary}).

\subsection{What recalibration corrects}\label{subsec:efficiency}

By \Cref{prop:scale}, the smallest loss that recalibration can achieve is $(H(\hE)/\beta(\hE))\,c\log(1/c)(1+o(1))$. The next result compares it with the loss of a correctly specified agent.

\begin{proposition}[Limits of recalibration]\label{prop:efficiency}
Every perceived experiment $\hE$ satisfies $H(\hE)/\beta(\hE)\ge H(E)$, with equality if and only if $\hE$ is a Phillips--Edwards bias.
\end{proposition}

The Phillips--Edwards biases are the biases that recalibration by a single multiplier fully corrects. Every other bias leaves a loss that exceeds the correctly specified one by a constant factor even after the best recalibration. Without recalibration, a bias leaves the loss unchanged to first order only if it leaves every likelihood ratio unchanged: $R_c(\hE)/R_c(E)\to1$ if and only if $\hl_{10}=\lambda_{10}$. If $\beta(\hE)<1$, the ratio diverges by \Cref{cor:ranking}. If $\beta(\hE)\ge1$, it converges to $H(\hE)/H(E)$, and $H(\hE)\ge\beta(\hE)H(E)\ge H(E)$, with equality in both places only for a Phillips--Edwards bias with power one.
\section{Correlation Neglect}\label{sec:cn}

A second report that comes at no additional cost is valuable to an agent who neglects its correlation with the first if the likelihood ratios of the two reports are not positively correlated, or if she discounts her perceived evidence. Each observation is a pair of reports $X=(X^1,X^2)$ with values in a finite set $\mathcal Y$. The states are $\Theta=\{0,1\}$, with different optimal actions. In state $i$ the pair has a joint distribution $E_i$ with full support on $\mathcal Y\times\mathcal Y$, and each report has the same marginal distribution $G_i$, where $G_0\ne G_1$. Both agents know the marginal distributions. An agent with \emph{correlation neglect} treats the two reports as independent: her perceived experiment is $G\otimes G:=(G_i\otimes G_i)_{i\in\Theta}$. The agent who uses one report ignores the second: her perceived experiment is $G\otimes N:=(G_i\otimes N)_{i\in\Theta}$ for a distribution $N$ with full support on $\mathcal Y$ that does not depend on the state. Both agents pay $c$ for each pair, so the second report is free. For each state $i$, let $r_i:=G_j/G_i$ be the likelihood ratio of a single report against state $i$, where $j$ is the other state. The next theorem compares the two agents.

\begin{theorem}[Correlation neglect]\label{thm:cn}
As $c\to0$,
\[
 \frac{R_c(G\otimes G)}{R_c(G\otimes N)}\longrightarrow
 \begin{cases}
 1/2 & \text{if }\Cov_i\bigl(r_i(X^1),r_i(X^2)\bigr)\le0\text{ in both states},\\[2pt]
 \infty & \text{if }\Cov_i\bigl(r_i(X^1),r_i(X^2)\bigr)>0\text{ in some state}.
 \end{cases}
\]
\end{theorem}

The agent who uses one report is correctly specified for the report that she uses, and her loss is of order $c\log(1/c)$. The agent with correlation neglect accumulates perceived evidence twice as fast. If the likelihood ratios of the two reports are not positively correlated in either state, she passes the criterion of \Cref{prop:criterion}, and her loss is half of the other agent's to first order. If they are positively correlated in some state, agreeing reports carry less evidence than she believes, she stops too early, and she is in the mistake regime. Positive correlation in one state is enough, and it can be arbitrarily weak.

When the reports are binary, $r_i$ is a monotone function of the report, and the sign of the covariance in \Cref{thm:cn} is the sign of the correlation between the two reports in state $i$. When the reports are independent conditional on the state, the agent with correlation neglect is correctly specified.

The next result shows that the second report is valuable, whatever the correlation, once the agent discounts her perceived evidence.

\begin{proposition}[Discounting the reports]\label{prop:half}
The agent with correlation neglect has $\beta(G\otimes G)>1/2$. Recalibrated with a multiplier $\tau\le\beta(G\otimes G)$, her loss is $R_c(G\otimes N)/(2\tau)\,(1+o(1))$ as $c\to0$.
\end{proposition}

With the multiplier $\tau=1/2$, the agent counts each of the two reports at half weight and does as well to first order as the agent who uses one report. With the multiplier $\tau=\beta(G\otimes G)$, she does strictly better at every small cost. The best multiplier depends on the joint distribution of the reports, and the multiplier $1/2$ does not: it keeps the agent in the sampling regime whatever the correlation. No larger multiplier has this property. For every $\tau>1/2$ there is a joint distribution of the reports with the same marginal distributions under which the recalibrated agent is in the mistake regime (\Cref{lem:half} in \Cref{app:applications}).

These comparisons take the second report as free. Suppose instead that each report costs $c$, so that a pair costs $2c$, and that the agent who uses one report buys single reports. By \Cref{thm:welfare}, doubling the cost doubles the loss of an agent in the sampling regime to first order. The limit $1/2$ in \Cref{thm:cn} then becomes $1$, and the loss of the recalibrated agent in \Cref{prop:half} becomes $R_c(G\otimes N)/\tau\,(1+o(1))$, which is smallest at $\tau=\beta(G\otimes G)$. If the covariance in \Cref{thm:cn} is positive in some state, then $\beta(G\otimes G)<1$, and the agent who buys single reports does better at small costs than the agent with correlation neglect under every multiplier. The value of the second report in \Cref{prop:half} is therefore the value of a report that arrives with the first at no additional cost.

\begin{example}[Finite costs]\label{ex:finite}
In the example of \Cref{subsec:example}, let each report be correct with probability $3/4$, and let the second report repeat the first with probability $\rho\in(0,1)$. The covariance in \Cref{thm:cn} is positive in both states for every $\rho>0$, so the agent who uses one report does better at all sufficiently small costs. The agent with correlation neglect multiplies her odds by $9$ when the reports agree, and the correct factor is $6$ if $\rho=1/5$ and $21/5$ if $\rho=1/2$. Her false-confidence exponents are $\log6/\log9=0.82$ and $\log(21/5)/\log9=0.65$.

\begin{table}[ht]
\centering
\begin{tabular}{@{}lcccc@{}}
\toprule
$c$ & $10^{-4}$ & $10^{-6}$ & $10^{-8}$ & $10^{-12}$\\
\midrule
One report & 17.52 & 25.88 & 34.32 & 51.18\\
Neglect, $\rho=1/5$ & 15.70 & 33.43 & 27.92 & 102.57\\
Neglect, $\rho=1/2$ & 39.98 & 194.14 & 263.90 & 7928.40\\
\midrule
Ratio, $\rho=1/5$ & 0.90 & 1.29 & 0.81 & 2.00\\
Ratio, $\rho=1/2$ & 2.28 & 7.50 & 7.69 & 154.91\\
\bottomrule
\end{tabular}
\caption{Loss divided by $c$ of the agent who uses one report and of the agent with correlation neglect, and the loss of the second agent divided by the loss of the first.}
\label{tab:finite}
\end{table}

\Cref{tab:finite} reports the two losses and their ratio, computed from \Cref{lem:boundary}. With $\rho=1/2$ the agent who uses one report does better at every cost in the table. With $\rho=1/5$ the ranking is different at each successive cost in the table. The stopping boundaries are integers, and the ratio jumps when the agent with correlation neglect raises her boundary. The ranking of \Cref{thm:cn} is a statement about the limit: with weak correlation, the cost below which it holds can be many orders of magnitude smaller than the loss from a mistake.
\end{example}

\section{Overprecision and Underprecision}\label{sec:precision}

An agent who underestimates the precision of a binary signal does better at small costs than an agent who overestimates it, whatever the sizes of the two biases. Each observation is a success or a failure. The states are $\Theta=\{0,1\}$, with different optimal actions, and the probability of a success is $p_i$ in state $i$, where $0<p_0<p_1<1$. The agent perceives the probabilities $\hp_0<\hp_1$. Let
\[
 \hat t:=\frac{\log\bigl((1-\hp_0)/(1-\hp_1)\bigr)}{\log\bigl(\hp_1(1-\hp_0)\bigr)-\log\bigl(\hp_0(1-\hp_1)\bigr)}
\]
be the frequency of successes at which the perceived evidence for the two states is equal. The next lemma states when the agent satisfies \Cref{ass:consistency} and when she is protected from mistakes in each state.

\begin{lemma}[Bernoulli observations]\label{lem:bernoulli}
\Cref{ass:consistency} holds if and only if $p_0<\hat t<p_1$. In this case, $\beta_0\ge1$ if and only if $\hp_0\ge p_0$, and $\beta_1\ge1$ if and only if $\hp_1\le p_1$.
\end{lemma}

The agent is protected from mistakes in state $0$ if she does not understate the probability of a success in that state, and in state $1$ if she does not overstate it. The reason is that the perceived likelihood ratio against the true state, whose mean the test \eqref{eq:test} compares with one, satisfies
\begin{equation}\label{eq:endpoints}
 \E_0\biggl[\frac{\hE_1(X_1)}{\hE_0(X_1)}\biggr]-1=\frac{(p_0-\hp_0)(\hp_1-\hp_0)}{\hp_0(1-\hp_0)},\qquad
 \E_1\biggl[\frac{\hE_0(X_1)}{\hE_1(X_1)}\biggr]-1=\frac{(\hp_1-p_1)(\hp_1-\hp_0)}{\hp_1(1-\hp_1)}.
\end{equation}
The frequency $\hat t$ lies between $\hp_0$ and $\hp_1$. Hence the agent is in the sampling regime if and only if $p_0\le\hp_0<\hp_1\le p_1$.

An agent has \emph{overprecision} if $\hp_0<p_0$ and $\hp_1>p_1$, and \emph{underprecision} if $p_0<\hp_0<\hp_1<p_1$. An overprecise agent perceives the two states as easier to tell apart than they are, and an underprecise agent as harder. The next theorem ranks the two classes.

\begin{theorem}[Underprecision and overprecision]\label{thm:precision}
For every underprecise $\hF$ and every overprecise $\hG$, $R_c(\hF)/R_c(\hG)\to0$ as $c\to0$.
\end{theorem}

Every underprecise agent is in the sampling regime. An overprecise agent who satisfies \Cref{ass:consistency} is in the mistake regime, with an exponent below one in both states, and the loss of an overprecise agent who violates it does not converge to zero (\Cref{lem:wrong} in \Cref{app:applications}). The ranking is uniform over the two classes: an underprecise agent with nearly uninformative perceived signals does better at small costs than an overprecise agent whose perceived probabilities are nearly correct. The cost below which the underprecise agent does better depends on the pair. With equal prior probabilities and a loss of one from a wrong action, an agent with $\hp_1-\hp_0\le2c$ takes no observation at cost $c$ (\Cref{lem:onedraw}), and her loss is $1/2$.

An agent can perceive a less informative signal without being underprecise. Let $(p_0,p_1)=(0.30,0.70)$ and $(\hp_0,\hp_1)=(0.15,0.35)$, so that the agent perceives the true signal with half of the successes recorded as failures. Then $\hat t=0.24<p_0$, and she violates \Cref{ass:consistency}. An agent's perceived probabilities can also both exceed the true ones, as when she overestimates an ability that raises the probability of a success in both states. If she satisfies \Cref{ass:consistency}, her exponent is below one and decreases in the size of the bias (\Cref{prop:ability} in the Online Appendix).

\section{Uncertainty about the Signal Structure}\label{sec:caution}

The agents of the previous sections are dogmatic: each is certain of one perceived experiment. A \emph{cautious} agent is uncertain about the signal structure. She believes that a structure $m$ is drawn once from a finite set $\mathcal M$, jointly with the state, and that the observations are then drawn independently from $\hE^m_i$ in state $i$. Her prior assigns probability $\mu_{im}>0$ to each pair $(i,m)$, with $\sum_m\mu_{im}=\mu_i$. All distributions have full support, and $\hE^m_i\ne\hE^{m'}_j$ whenever $a_i\ne a_j$. The true experiment $E$ is fixed, so welfare is evaluated conditional on the true signal structure.

The model of \Cref{sec:model} covers this agent when the pairs $(i,m)$ take the place of the states in her beliefs and the cell of an action $a\in\cA^*$ is $\{(i,m):a_i=a\}$. Accordingly, let
\[
 \Gamma_a(\nu):=\min_{(k,m):\,a_k\ne a}\KL{\nu}{\hE^m_k}-\min_{(j,m):\,a_j=a}\KL{\nu}{\hE^m_j},
\]
and define $\delta_i$, $\beta_i(a)$, $\beta$, and $H$ from $\Gamma_a$ as before. If $\delta_i>0$ in every state $i$, \Cref{thm:welfare} holds for the cautious agent with these quantities (\Cref{lem:caution} in \Cref{app:applications}). The next result gives her loss when she does not rule out the true structure.

\begin{proposition}[Cautious agents]\label{prop:caution}
If $\hE^m=E$ for some $m\in\mathcal M$, the loss of the cautious agent is $H\,c\log(1/c)(1+o(1))$ as $c\to0$, and her evidence rate in each state $i$ is
\[
 \delta_i=\min_{(k,m):\,a_k\ne a_i}\KL{E_i}{\hE^m_k}.
\]
\end{proposition}

A cautious agent who does not rule out the true structure is in the sampling regime. To become confident of a wrong action, she must find the observations much more likely under some other structure than under the true one. The corresponding likelihood ratio is a martingale under the true experiment, so the probability of this event is at most of order $c$. Her caution has a cost: she samples until the evidence rules out every structure under which another action is optimal, including structures that are close to the truth, and her evidence rate in state $i$ is the divergence of $E_i$ from the closest such distribution. This rate is at most the rate $\min_{k\notin\Theta_{a_i}}I_{ik}(E)$ of an agent who knows the structure, and adding structures to $\mathcal M$ can only lower it: the more structures she entertains, the longer she samples. Entertaining the true structure is sufficient for the sampling regime and not necessary: an underprecise agent of \Cref{sec:precision} is certain of a wrong structure and is in the sampling regime. The next corollary compares the cautious agent with dogmatic agents.

\begin{corollary}[Cautious and dogmatic agents]\label{cor:caution}
Let a cautious agent have $\hE^m=E$ for some $m\in\mathcal M$, and let a dogmatic agent satisfy \Cref{ass:consistency} and be in the mistake regime. Then the loss of the cautious agent divided by the loss of the dogmatic agent converges to zero as $c\to0$.
\end{corollary}

With two states, the same holds for a dogmatic agent who violates \Cref{ass:consistency}, because her loss does not converge to zero (\Cref{lem:wrong}). The cost below which the cautious agent does better depends on how close the structures that she entertains are to the true one, as the following example shows.

\begin{example}[Ability]\label{ex:ability}
The quality of a project is low in state $0$ and high in state $1$. In each period the project succeeds with probability $0.25$ if its quality is low and with probability $0.65$ if its quality is high. The states are equally likely, the agent accepts or rejects the project, and a wrong action costs one. A dogmatic agent is overprecise: she perceives the probabilities $0.15$ and $0.80$. A cautious agent is uncertain about her ability. She assigns equal probabilities to the true pair of probabilities and to the pair $(0.45,0.85)$ of an agent with a higher ability, independently of the state.

The dogmatic agent satisfies \Cref{ass:consistency} and is in the mistake regime, with $\beta=0.49$. The cautious agent is in the sampling regime by \Cref{prop:caution}. Her sampling coefficient is $H=7.69$, against $2.91$ for an agent who knows her ability, because she must rule out low quality under the higher ability, whose probability of a success, $0.45$, is closer than $0.25$ to the true probability $0.65$ in the high state. \Cref{tab:ability} reports the losses of the two agents.

\begin{table}[ht]
\centering
\begin{tabular}{@{}lcccccc@{}}
\toprule
$c$ & $10^{-2}$ & $10^{-3}$ & $10^{-4}$ & $10^{-5}$ & $10^{-6}$ & $10^{-7}$\\
\midrule
Cautious agent & 18.51 & 40.63 & 59.26 & 77.68 & 95.82 & 113.78\\
Dogmatic agent & 14.21 & 33.98 & 85.19 & 238.61 & 664.16 & 2010.58\\
Ratio & 1.30 & 1.20 & 0.70 & 0.33 & 0.14 & 0.06\\
\bottomrule
\end{tabular}
\caption{Loss divided by $c$ of the cautious agent and of the dogmatic agent, and the loss of the first divided by the loss of the second.}
\label{tab:ability}
\end{table}

The dogmatic agent does better at the costs $10^{-2}$ and $10^{-3}$, and the cautious agent does better at every smaller cost in the table. At $c=10^{-4}$, in the high state the cautious agent takes $81$ observations on average and rejects the project with probability $0.0015$, and the dogmatic agent takes $16$ observations and rejects it with probability $0.010$.

With other probabilities the cautious agent does better only at costs that are smaller by many orders of magnitude. Suppose that the dogmatic agent perceives the probabilities $0.30$ and $0.70$, and that the cautious agent assigns probability $0.05$ to the true pair, $0.05$ to the pair of the dogmatic agent, and $0.90$ to the pair $(0.60,0.75)$. Then $\beta=0.73$ and $H=96.0$, and the cautious agent does better only at costs below about $10^{-13}$. At $c=10^{-4}$ her loss is $52$ times the loss of the dogmatic agent.
\end{example}

Cautiousness is not always less harmful than dogmatism. A dogmatic agent in the sampling regime can have a larger evidence rate than a cautious agent whose set contains the truth. Suppose that a binary signal matches the state with probability $0.75$, the dogmatic agent perceives the probability $0.70$, and the cautious agent entertains the probabilities $0.51$, $0.70$, and $0.75$. Both agents are in the sampling regime, and the evidence rates are $0.424$ for the dogmatic agent and $0.141$ for the cautious agent in each state, so the dogmatic agent's loss is about one third of the cautious agent's at small costs.
\section{Comparison with a Fixed Sample Size}\label{sec:fixed}

With a given number of observations, biases are ranked by a different index, and the ranking can be the opposite of the ranking under sequential sampling. An agent in the mistake regime does better at small costs with the best fixed sample size than with her own stopping policy. A given number of observations describes an agent whose sample is set by someone else, for example by a testing protocol. \citet{FII2024} characterize the ranking for this case. In their setting the agent receives $n$ observations at no cost and then takes an action that maximizes her expected payoff under $\pi_n$. We write $\Rfix_n(\hE)$ for her expected loss from mistakes under the true experiment. Their ranking holds across decision problems. Ours fixes the decision problem; with two states, the regime of an agent does not depend on it, and the ranking of two agents in the sampling regime depends on it only through the prior. Throughout the section $\Theta=\{0,1\}$, the two states have different optimal actions, and \Cref{ass:consistency} holds.

\subsection{The efficiency index}\label{subsec:index}

\citet{FII2024} show that $\Rfix_n(\hE)=e^{-nw+o(n)}$ as $n\to\infty$, where $w:=\min\{w_0,w_1\}$ and
\[
 w_i:=\min\bigl\{\KL{\nu}{E_i}:\ \E_\nu\hl_{10}=0\bigr\}
\]
is the smallest divergence from $E_i$ of a distribution under which the perceived evidence for the two states is equal. They call $w$ the learning efficiency index. With a large fixed sample, a bias with a larger index is less harmful. The index of a correctly specified agent is the \emph{Chernoff information} $\Ch(E):=-\min_{s\in[0,1]}\log\sum_xE_1(x)^sE_0(x)^{1-s}$ of the true experiment. Every bias has $w\le\Ch(E)$, with equality if and only if it is a Phillips--Edwards bias \citep[Proposition~3]{FII2024}.

The index is determined by the functions $\psi_i$ of \Cref{sec:reaction}.

\begin{lemma}[Dual form of the efficiency index]\label{lem:index}
In each state $i$, $w_i=-\min_{s\ge0}\psi_i(s)$.
\end{lemma}

With a fixed sample size, the agent errs in state $i$ when the perceived evidence after $n$ observations points to the wrong state, and the probability of this event is governed by the depth $-\min_s\psi_i(s)$ of the curve. Under sequential sampling, the agent errs when the perceived evidence against the true state reaches a level of about $\log(1/c)$ at some time, and the root and the slope at zero matter (\Cref{prop:roots}). Multiplying all perceived log-likelihood ratios by a constant rescales the argument of $\psi_i$: it leaves the depth unchanged and changes the root and the slope. \Cref{fig:curves} shows the curves for the two agents of \Cref{ex:asymmetric} below.

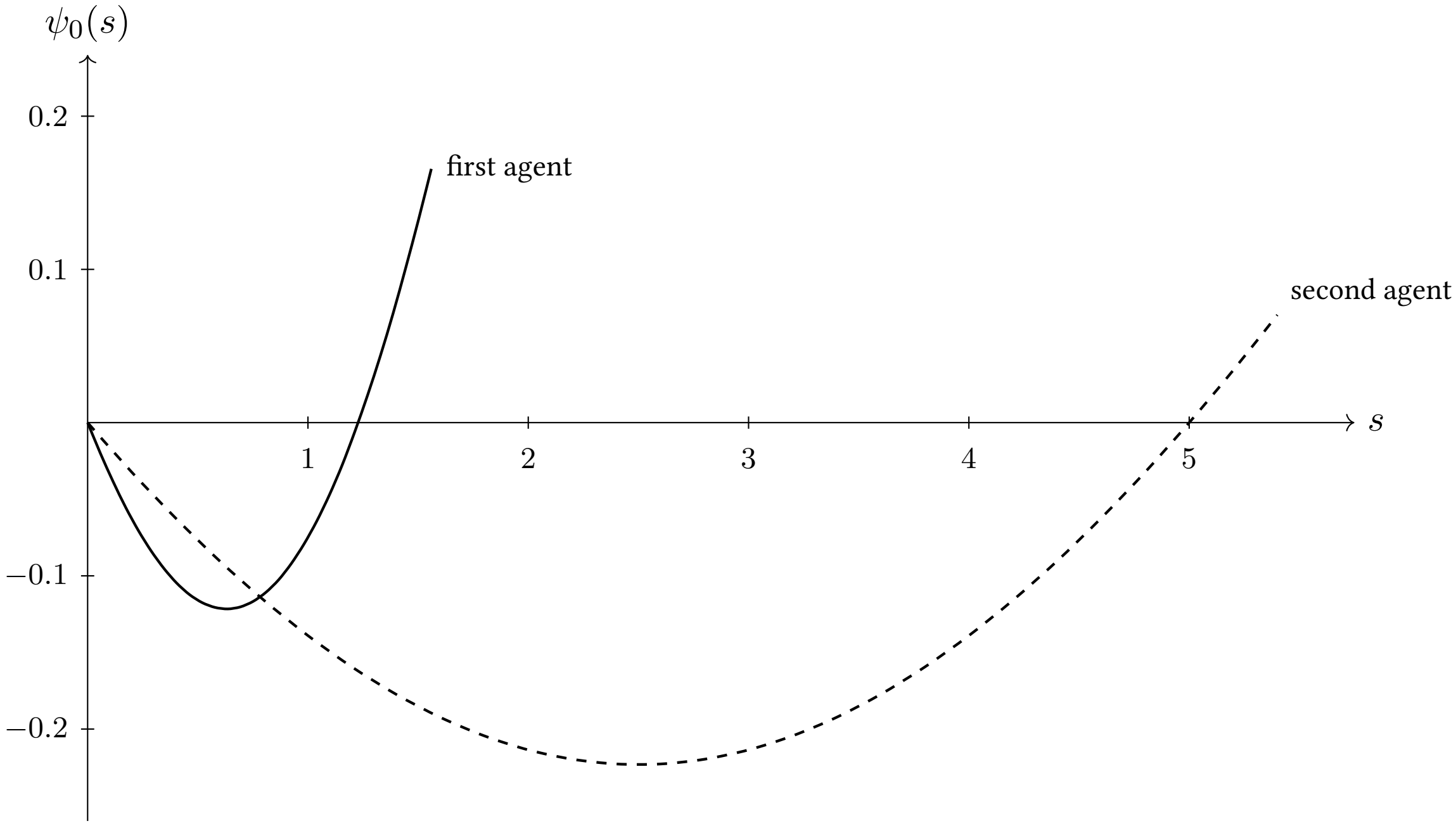
\begin{figure}[t]
\centering
\begin{tikzpicture}[x=2.3cm,y=16cm]
\draw[->] (0,0)--(5.75,0) node[right] {$s$};
\draw[->] (0,-0.26)--(0,0.24) node[above] {$\psi_0(s)$};
\foreach \x in {1,2,3,4,5} {\draw (\x,0.004)--(\x,-0.004) node[below=2pt] {\footnotesize $\x$};}
\foreach \y/\lab in {-0.2/-0.2,-0.1/-0.1,0.1/0.1,0.2/0.2} {\draw (0.03,\y)--(-0.03,\y) node[left] {\footnotesize $\lab$};}
\draw[thick] plot[smooth] coordinates {(0.000,0.0000) (0.058,-0.0201) (0.116,-0.0386) (0.173,-0.0554) (0.231,-0.0706) (0.289,-0.0839) (0.347,-0.0953) (0.404,-0.1047) (0.462,-0.1122) (0.520,-0.1175) (0.578,-0.1206) (0.636,-0.1216) (0.693,-0.1203) (0.751,-0.1167) (0.809,-0.1108) (0.867,-0.1026) (0.924,-0.0921) (0.982,-0.0793) (1.040,-0.0643) (1.098,-0.0470) (1.156,-0.0275) (1.213,-0.0058) (1.271,0.0180) (1.329,0.0437) (1.387,0.0715) (1.444,0.1011) (1.502,0.1325) (1.560,0.1656)};
\draw[thick,dashed] plot[smooth] coordinates {(0.000,0.0000) (0.200,-0.0323) (0.400,-0.0624) (0.600,-0.0904) (0.800,-0.1159) (1.000,-0.1390) (1.200,-0.1595) (1.400,-0.1773) (1.600,-0.1923) (1.800,-0.2044) (2.000,-0.2136) (2.200,-0.2197) (2.400,-0.2228) (2.600,-0.2228) (2.800,-0.2197) (3.000,-0.2136) (3.200,-0.2044) (3.400,-0.1923) (3.600,-0.1773) (3.800,-0.1595) (4.000,-0.1390) (4.200,-0.1159) (4.400,-0.0904) (4.600,-0.0624) (4.800,-0.0323) (5.000,0.0000) (5.200,0.0342) (5.400,0.0703)};
\node[right] at (1.57,0.1656) {\footnotesize first agent};
\node[right] at (5.4,0.085) {\footnotesize second agent};
\end{tikzpicture}
\caption{The function $\psi_0$ for the two agents of \Cref{ex:asymmetric}. The curve of the second agent is deeper, and her curve $\psi_1$ has the same depth, so she does better with a large fixed sample. Both curves have a root of at least one, and the curve of the first agent is steeper at zero; the same holds for $\psi_1$, so the first agent does better under sequential sampling at small costs.}
\label{fig:curves}
\end{figure}

\subsection{Opposite rankings}\label{subsec:reversal}

Every Phillips--Edwards bias attains the largest efficiency index, whatever its power, and under sequential sampling a power above one puts the agent in the mistake regime (\Cref{thm:power}). The two rankings can therefore be opposite.

\begin{proposition}[Opposite rankings]\label{prop:opposite}
Let $\hE$ be a Phillips--Edwards bias with power $\gamma>1$, and let $\hF$ be a perceived experiment that satisfies \Cref{ass:consistency}, has $\beta(\hF)\ge1$, and is not a Phillips--Edwards bias. Then
\[
 \lim_{n\to\infty}\frac{\Rfix_n(\hE)}{\Rfix_n(\hF)}=0\qquad\text{and}\qquad\lim_{c\to0}\frac{R_c(\hF)}{R_c(\hE)}=0.
\]
\end{proposition}

A perceived experiment $\hF$ with these properties exists for every true experiment (\Cref{lem:exists} in \Cref{app:fixed}). With a fixed sample size, a common power on all log-likelihood ratios does not change the sign of the perceived evidence, so it does not change the rate at which the probability of a mistake vanishes. Under sequential sampling, the agent's confidence determines when she stops, and the power changes her confidence.

\begin{example}[Asymmetric updating]\label{ex:asymmetric}
Each observation is a binary signal that matches the state with probability $0.8$. As in Example 1 of \citet{FII2024}, an agent multiplies the log-likelihood ratio of a signal for state $1$ by one factor and that of a signal for state $0$ by another. The first agent uses the factors $(0.7,0.5)$ and the second agent uses $(0.2,0.2)$.\footnote{With two states, every such pair of factors corresponds to a perceived experiment (\Cref{prop:implement} in the Online Appendix).} In their example the first agent uses the factors $(0.9,0.7)$. The comparisons below hold with these factors as well, but her exponent is then $1.0007$, at the boundary between the two regimes. \Cref{tab:asymmetric} reports the quantities of \Cref{sec:reaction} and the efficiency index for the two agents and for a correctly specified agent.

\begin{table}[ht]
\centering
\begin{tabular}{@{}lccccccc@{}}
\toprule
Factors & $e^{\psi_0(1)}$ & $e^{\psi_1(1)}$ & $\beta$ & $\delta_0/\log4$ & $\delta_1/\log4$ & $H$ & $w$\\
\midrule
$(0.7,0.5)$ & 0.9278 & 0.7031 & 1.23 & 0.26 & 0.46 & 2.171 & 0.122\\
$(0.2,0.2)$ & 0.8702 & 0.8702 & 5 & 0.12 & 0.12 & 6.011 & 0.223\\
$(1,1)$ & 1 & 1 & 1 & 0.60 & 0.60 & 1.202 & 0.223\\
\bottomrule
\end{tabular}
\caption{Asymmetric updating. The sampling coefficient $H$ is computed at the prior $\mu_0=\mu_1=1/2$.}
\label{tab:asymmetric}
\end{table}

The ranking of the two agents with a large fixed sample differs from their ranking with one observation and under sequential sampling. With one observation, the first agent's posterior lies between the second agent's posterior and the correct one after each signal, and she obtains weakly higher welfare in every decision problem by Proposition 1 of \citet{FII2024}. With a large fixed sample, the second agent does better, as they show, because her bias is a Phillips--Edwards bias and the first agent's is not: the efficiency indices are $0.223$ and $0.122$. Under sequential sampling, both agents are in the sampling regime and the first agent has the larger evidence rate in both states, so she does better at small costs for every prior. At equal prior probabilities the ratio of the second agent's loss to the first agent's converges to $2.77$ as $c\to0$.
\end{example}

\subsection{Correlation, precision, and cautiousness}\label{subsec:applications}

\paragraph{Correlation neglect.}
In the setting of \Cref{sec:cn}, the agent with correlation neglect has a strictly larger efficiency index than the agent who uses one report, whatever the joint distribution of the reports \citep[Corollary~3]{FII2024}. With a fixed sample size, the agent's action depends only on the sign of her perceived evidence, and the second report makes this sign a better indicator of the state even when the agent neglects its correlation with the first. Under sequential sampling, the size of her perceived evidence determines when she stops, and by \Cref{thm:cn} the second report lowers her loss only if the likelihood ratios of the two reports are not positively correlated. In the example of \Cref{subsec:example}, the efficiency indices are $0.189$ for the agent with correlation neglect and $0.144$ for the agent who uses one report, and the latter does better under sequential sampling at every cost below $10^{-2}$ in \Cref{tab:example}.

\paragraph{Precision.}
In the setting of \Cref{sec:precision}, the efficiency index depends on the bias only through $\hat t$, the frequency at which the agent switches actions in a large sample. The index is largest at the value $t^*$ of $\hat t$ for a correctly specified agent and falls as $\hat t$ moves away from $t^*$ in either direction (\Cref{lem:berindex} in \Cref{app:fixed}). Some overprecise agents are outperformed by every underprecise agent \citep[Corollary~2]{FII2024}, but an overprecise agent with $\hat t=t^*$ has the largest efficiency index, and an underprecise agent with $\hat t\ne t^*$ has a smaller one. Under sequential sampling, each perceived probability matters separately (\Cref{lem:bernoulli}), and the ranking of \Cref{thm:precision} is uniform over the two classes. After the best recalibration, the ranking of agents by $\hat t$ under sequential sampling agrees with the ranking for a fixed sample size on each side of $t^*$ (\Cref{prop:shape} in the Online Appendix).

\paragraph{Cautious agents.}
For cautious agents, the ranking with a large fixed sample is determined by an efficiency index that does not depend on the agent's prior over structures \citep[Theorem~2]{FII2024}, and a cautious agent whose set contains the true structure can have a smaller index than a dogmatic agent. In \Cref{ex:ability}, the index is $0.0723$ for the dogmatic agent and $0.0206$ for the cautious agent. The cautious agent entertains the higher ability, under which a low-quality project succeeds with probability $0.45$. She therefore takes a frequency of successes below $0.55$ for low quality, although a high-quality project succeeds with probability $0.65$. Under sequential sampling, by \Cref{cor:caution}, the cautious agent does better at small costs than every dogmatic agent in the mistake regime.

\subsection{The best fixed sample size}\label{subsec:imposed}

Suppose that each observation costs $c$ and that the number $n$ of observations is set for the agent, who then takes an action that maximizes her expected payoff under $\pi_n$. Her loss is $cn+\Rfix_n(\hE)$. The next proposition gives the loss at the best number of observations.

\begin{proposition}[Best fixed sample size]\label{prop:imposed}
As $c\to0$,
\[
 \min_{n\ge0}\bigl\{cn+\Rfix_n(\hE)\bigr\}=\frac{1}{w}\,c\log(1/c)\,(1+o(1)).
\]
\end{proposition}

The best number of observations is $(1/w)\log(1/c)(1+o(1))$, and at this number the loss from mistakes is of a smaller order than the sampling costs. The number depends on the index $w$, so setting it requires knowledge of the true experiment and of the bias.

An agent in the mistake regime does better at small costs with the best fixed sample size than with her own stopping policy, under which her loss is of a larger order by \Cref{thm:welfare}. With a fixed sample size her confidence does not determine when she stops, so false confidence does not shorten her sample. The cost of a fixed sample size is that the sample does not respond to the observations, and for an agent in the sampling regime this cost can dominate. Such an agent does better at small costs with her own stopping policy if $H<1/w$ and with the best fixed sample size if $H>1/w$. A correctly specified agent has $H(E)\le1/\Ch(E)$, because her stopping policy minimizes her loss among all policies. An underreaction with power $\gamma$ has the index $\Ch(E)$ and the sampling coefficient $H(E)/\gamma$ (\Cref{thm:power}). Hence an agent who underreacts does better at small costs with her own stopping policy if $\gamma>H(E)\Ch(E)$ and with the best fixed sample size if $\gamma<H(E)\Ch(E)$. In \Cref{ex:asymmetric}, $H(E)\Ch(E)=0.27$ at equal prior probabilities, so the second agent, whose power is $0.2$, does better with the best fixed sample size. The first agent has $H=2.171$ and $1/w=8.23$ and does better with her own stopping policy.

In the example of \Cref{subsec:example}, the agent with correlation neglect is in the mistake regime. The best fixed sample has $29$ observations at $c=10^{-4}$, and her loss is $33.8c$, against $40.0c$ under her own stopping policy (\Cref{tab:example}). At $c=10^{-6}$ the two losses are $56.8c$ and $194.1c$. Her own stopping policy does better at $c=10^{-3}$, with a loss of $19.2c$ against $22.6c$. The agent who uses one report has $H=1.82$ and $1/w=6.95$. Her loss at $c=10^{-4}$ is $17.5c$ under her own stopping policy and $42.0c$ with the best fixed sample, which has $35$ observations.

\section{Concluding Remarks}\label{sec:conclusion}

When an agent decides how much information to acquire, a learning bias affects her welfare through the confidence at which she stops. In our applications, the biases that make the agent perceive more evidence than there is lead to mistakes whose cost vanishes more slowly than the sampling costs of any agent, and the biases that make her perceive less evidence raise her sampling costs by a constant factor. An agent with a bias of the first kind does better at small costs when the number of her observations is set for her.

Several questions remain open. First, our results hold each bias fixed as the cost vanishes, and the examples show that the ranking can change several times before the limit applies. Bounds on the cost below which the asymptotic ranking holds, uniform over a class of biases, would make the comparison applicable at a given cost and would allow the bias to shrink with the cost. Second, when two agents are in the mistake regime with the same exponent, or in the sampling regime with the same sampling coefficient, the terms that we characterize do not rank them. Third, \Cref{ass:consistency} excludes biases under which the agent's belief settles on a wrong action or on no action in some state. \Citet{FII2024} rank such biases for a fixed sample size; under sequential sampling the time that the agent spends before a mistake also enters her loss. Fourth, an agent who chooses the number of observations in advance, as in \citet{MS2002}, is an intermediate case between a sample size that is set for her and sequential sampling: her bias affects the size of her sample, and the sample does not depend on the observations. A comparison of her loss with the two losses of \Cref{subsec:imposed} would separate the effect of a bias on the size of the sample from its effect on when the agent stops given the observations. Fifth, signals are finite, which excludes Gaussian signals with a misperceived variance. Finally, the agent in our model has one source of observations. When she can choose among experiments in each period, as in \citet{Chernoff1959}, a bias also changes which experiments she runs.

\bibliographystyle{plainnat}
\bibliography{refs}

\clearpage

\part*{Appendix}
\addcontentsline{toc}{part}{Appendix}
\appendix
\numberwithin{equation}{section}
\numberwithin{lemma}{section}

\section{Preliminaries and Proof of \texorpdfstring{Lemma~\ref{lem:confidence}}{Lemma 1}}\label{app:prelim}

Throughout the appendices, $\varphi:=\log(1/c)$, and $\bar\lambda:=\max_{j,k,x}|\hl_{jk}(x)|$ bounds the perceived evidence of one observation. The smallest positive loss and the largest loss are $\ell_*:=\min\{\ell(a,i):\ell(a,i)>0\}$ and $\ell^*:=\max_{a,i}\ell(a,i)$. For a belief $\pi$ on $\Theta$,
\[
 G(\pi):=\min_{a\in\cA}\sum_{i\in\Theta}\pi_i\,\ell(a,i),\qquad \zeta(\pi):=1-\max_{a\in\cA^*}\pi(\Theta_a)
\]
are the expected loss from stopping and the probability outside the most likely cell. We write $\hat\E_\pi$ and $\hat\Prob_\pi$ for expectation and probability when the state is drawn from $\pi$ and the observations are drawn independently from $\hE_i$ in state $i$, and $\pi'$ for the belief after one observation. The empirical distribution of $X_1,\ldots,X_n$ is $\hat\nu_n$.

Since $u(a,i)=u(a_i,i)-\ell(a,i)$, a policy maximizes the agent's perceived payoff if and only if it minimizes her perceived loss $\hat\E_\mu[\ell(a,i)+cT]$. The next lemma describes the policy that she uses.

\begin{lemma}[The agent's problem]\label{lem:dp}
For a belief $\pi$, let $\hat V_c(\pi)$ be the infimum of $\hat\E_\pi[\ell(a,i)+cT]$ over stopping policies $(T,a)$. Then
\begin{equation}\label{eq:bellman}
 \hat V_c(\pi)=\min\bigl\{G(\pi),\ c+\hat\E_\pi\hat V_c(\pi')\bigr\}.
\end{equation}
The policy that stops the first time at which $\hat V_c(\pi_n)=G(\pi_n)$ and then takes an action that attains $G(\pi_n)$ attains the infimum, and its stopping time $T$ satisfies $c\,\hat\E_\pi T\le G(\pi)$.
\end{lemma}

\begin{proof}[Proof of \Cref{lem:dp}]
A policy with $\hat\E_\pi T=\infty$ has infinite perceived loss. For a policy with $\hat\E_\pi T<\infty$, replacing its action by one that attains $G(\pi_T)$ weakly lowers its perceived loss, which then equals $\hat\E_\pi[G(\pi_T)+cT]$. Let $V^n$ be the infimum over policies with $T\le n$. Backward induction gives $V^0=G$ and $V^n(\pi)=\min\{G(\pi),c+\hat\E_\pi V^{n-1}(\pi')\}$, and $V^n$ decreases in $n$ to a limit $V^\infty\ge\hat V_c$. Truncating a policy with $\hat\E_\pi T<\infty$ at time $n$, with an action that attains $G(\pi_n)$ if $T>n$, raises its perceived loss by at most $\ell^*\hat\Prob_\pi(T>n)$, which vanishes as $n\to\infty$. Hence $V^\infty=\hat V_c$, and bounded convergence in the recursion gives \eqref{eq:bellman}.

Let $T$ be the first time at which $\hat V_c(\pi_n)=G(\pi_n)$. By \eqref{eq:bellman}, $\hat V_c(\pi_{n\wedge T})+c\,(n\wedge T)$ is a martingale under $\hat\Prob_\pi$, so $\hat\E_\pi\hat V_c(\pi_{n\wedge T})+c\,\hat\E_\pi(n\wedge T)=\hat V_c(\pi)\le G(\pi)$. Because $\hat V_c\ge0$, monotone convergence gives $c\,\hat\E_\pi T\le G(\pi)$. In particular, $T$ is finite almost surely, $\hat V_c(\pi_{n\wedge T})$ converges to $G(\pi_T)$ and is bounded by $\ell^*$, and bounded convergence gives $\hat\E_\pi[G(\pi_T)+cT]=\hat V_c(\pi)$.
\end{proof}

\begin{proof}[Proof of \Cref{lem:confidence}]
We first show that, for every belief $\pi$,
\begin{equation}\label{eq:G-bounds}
 \ell_*\,\zeta(\pi)\le G(\pi)\le\ell^*\,\zeta(\pi).
\end{equation}
The action of the most likely cell has a loss of at most $\ell^*$ outside this cell, which gives the upper bound. An action $a$ has a loss of at least $\ell_*$ in every state in which it is not optimal, and these states have probability at least $\zeta(\pi)$, which gives the lower bound.

Let $\mathcal J$ be the set of unordered pairs $\{j,k\}$ of states with $a_j\ne a_k$, let $J$ be the number of such pairs, and let
\[
 \eta_{\hE}:=\max_{\{j,k\}\in\mathcal J}\sum_{x\in\cX}\sqrt{\hE_j(x)\hE_k(x)},\qquad \Phi(\pi):=\sum_{\{j,k\}\in\mathcal J}\sqrt{\pi_j\pi_k}.
\]
Because $\hE_j\ne\hE_k$ for every pair in $\mathcal J$, $\eta_{\hE}<1$. After an observation $x$, which has probability $\sum_i\pi_i\hE_i(x)$ under $\hat\Prob_\pi$, the belief is $\pi'_j=\pi_j\hE_j(x)/\sum_i\pi_i\hE_i(x)$. Hence $\hat\E_\pi\sqrt{\pi'_j\pi'_k}=\sqrt{\pi_j\pi_k}\sum_x\sqrt{\hE_j(x)\hE_k(x)}$, and
\begin{equation}\label{eq:potential}
 \hat\E_\pi\Phi(\pi')\le\eta_{\hE}\,\Phi(\pi).
\end{equation}
The function $\Phi$ satisfies
\begin{equation}\label{eq:Phi-bounds}
 \sqrt{\zeta(\pi)/2}\le\Phi(\pi)\le J\sqrt{\zeta(\pi)}.
\end{equation}
For the lower bound, $\Phi(\pi)^2\ge\sum_{\mathcal J}\pi_j\pi_k=(1-\sum_{a\in\cA^*}\pi(\Theta_a)^2)/2\ge\zeta(\pi)/2$. For the upper bound, each pair in $\mathcal J$ has a member outside the most likely cell, whose probability is at most $\zeta(\pi)$.

Let $\epsilon:=\ell_*/(2\ell^*)$. Starting from a belief $\pi$ with $\zeta(\pi)>0$, let $N_\epsilon$ be the first time $n$ at which $\zeta(\pi_n)\le\epsilon\,\zeta(\pi)$. By \eqref{eq:Phi-bounds}, Markov's inequality, and \eqref{eq:potential},
\[
 \hat\Prob_\pi(N_\epsilon>n)\le\hat\Prob_\pi\Bigl(\Phi(\pi_n)>\sqrt{\epsilon\,\zeta(\pi)/2}\Bigr)\le\frac{\eta_{\hE}^n\,J\sqrt{\zeta(\pi)}}{\sqrt{\epsilon\,\zeta(\pi)/2}}=J\sqrt{2/\epsilon}\;\eta_{\hE}^n,
\]
so $\hat\E_\pi N_\epsilon\le\bar N:=\sum_{n\ge0}\min\{1,J\sqrt{2/\epsilon}\,\eta_{\hE}^n\}$, a bound that does not depend on $\pi$ or $c$. Let
\[
 \alpha_1:=1/\ell^*,\qquad\alpha_2:=2\bar N/\ell_*,
\]
and let $c$ be small enough that $\alpha_2c<\ell_*/(\ell^*+\ell_*)$. Since $\bar N\ge1$, $\alpha_1\le\alpha_2$.

\emph{Part \ref{it:conf-need}.} Suppose that $\zeta(\pi)>\alpha_2c$. The policy that samples until $N_\epsilon$ and then takes the action of the most likely cell has a perceived loss of at most $\ell^*\epsilon\,\zeta(\pi)+c\bar N<\ell_*\zeta(\pi)\le G(\pi)$, by \eqref{eq:G-bounds}. Hence stopping is not optimal at $\pi$. If the agent stops at $\pi$, then $\zeta(\pi)\le\alpha_2c$. Let $a$ be the action of the most likely cell. Its expected loss is at most $\ell^*\zeta(\pi)$, and every other action is not optimal in any state of $\Theta_a$ and has an expected loss of at least $\ell_*(1-\zeta(\pi))$. By the choice of $c$, $a$ is the unique action that attains $G(\pi)$, so the agent takes it.

\emph{Part \ref{it:conf-stop}.} If $\pi(\Theta_a)\ge1-\alpha_1c$, then $G(\pi)\le\ell^*\zeta(\pi)\le c$ by \eqref{eq:G-bounds}. Every policy that takes another observation has a perceived loss of at least $c$, so stopping is optimal, and the agent stops. By part \ref{it:conf-need}, she takes the action of the most likely cell, which is $a$.
\end{proof}

The next lemma bounds from above the agent's confidence when she stops. The proofs of \Cref{prop:roots} and \Cref{lem:wrong} use it.

\begin{lemma}[Confidence after the last observation]\label{lem:overshoot}
Let $\alpha_0:=\alpha_1\min_{j,x}\hE_j(x)/\max_{k,x}\hE_k(x)$, where $\alpha_1$ is the constant of \Cref{lem:confidence}. For every sufficiently small $c$, if the agent stops at a belief $\pi$ after at least one observation and takes action $a$, then $\pi(\Theta_a)\le1-\alpha_0c$.
\end{lemma}

\begin{proof}[Proof of \Cref{lem:overshoot}]
The agent did not stop at the preceding belief $\pi^-$, so $\pi^-(\Theta\setminus\Theta_a)>\alpha_1c$ by \Cref{lem:confidence}\ref{it:conf-stop}. One observation multiplies the probability of each state by at least $\min_{j,x}\hE_j(x)/\max_{k,x}\hE_k(x)$, so $\pi(\Theta\setminus\Theta_a)\ge\alpha_0c$.
\end{proof}

\section{Proofs for \texorpdfstring{Section~\ref{sec:welfare}}{Section 3}}\label{app:welfare}

For an action $a\in\cA^*$ and a state $j\in\Theta_a$, let $h_j(\nu):=\min_{k\notin\Theta_a}\E_\nu\hl_{jk}$, where $\E_\nu$ is the expectation when $X_1$ has distribution $\nu$. Because $\KL{\nu}{\hE_k}-\KL{\nu}{\hE_j}=\E_\nu\hl_{jk}$, \eqref{eq:gap} gives
\begin{equation}\label{eq:gap-maxmin}
 \Gamma_a(\nu)=\max_{j\in\Theta_a}h_j(\nu).
\end{equation}
We use the following identity: for every function $f:\cX\to\R$ and every state $i$,
\begin{equation}\label{eq:gibbs}
 \min_{\nu}\bigl\{\KL{\nu}{E_i}-\E_\nu f\bigr\}=-\log\E_i\bigl[e^{f(X_1)}\bigr],
\end{equation}
where the minimum is over distributions on $\cX$ and is attained only by the distribution proportional to $E_ie^f$. It follows from $\KL{\nu}{E_i}-\E_\nu f=\KL{\nu}{\nu_f}-\log\E_i[e^{f(X_1)}]$, where $\nu_f$ is that distribution.

The next lemma gives the properties of the exponent that \Cref{subsec:false} states and a dual test for its size. The proofs of \Cref{prop:false} and \Cref{prop:criterion} use it.

\begin{lemma}[Dual form of the exponent]\label{lem:dual}
Let $i$ be a state and $a\in\cA^*$ an action with $\Gamma_a(E_i)<0$.
\begin{enumerate}[label=\textup{(\roman*)}]
\item\label{it:dual-attained} The minimum in \eqref{eq:exponent} is attained, and $0<\beta_i(a)<\infty$.
\item\label{it:dual-test} For every $s>0$, $\beta_i(a)\ge s$ if and only if for every $j\in\Theta_a$ there are weights $\omega_k\ge0$, $k\notin\Theta_a$, with $\sum_k\omega_k=1$ and
\begin{equation}\label{eq:dual-test}
 \E_i\Bigl[\exp\Bigl(s\sum_{k\notin\Theta_a}\omega_k\,\hl_{jk}(X_1)\Bigr)\Bigr]\le1.
\end{equation}
\end{enumerate}
\end{lemma}

\begin{proof}[Proof of \Cref{lem:dual}]
For part \ref{it:dual-attained}, fix $j\in\Theta_a$. Since $h_j(\hE_j)=\min_{k\notin\Theta_a}\KL{\hE_j}{\hE_k}>0$, the set $\{\nu:\Gamma_a(\nu)>0\}$ is not empty, so $\beta_i(a)<\infty$. The set $\{\nu:\Gamma_a(\nu)\ge0\}$ is compact and does not contain $E_i$, so $\KL{\nu}{E_i}$ has a positive minimum on it. Because $\Gamma_a$ is bounded, $\beta_i(a)>0$, and the ratio in \eqref{eq:exponent} diverges along every sequence with $\Gamma_a(\nu)\to0$. Hence a minimizing sequence has a limit point with $\Gamma_a>0$, which attains the minimum by continuity.

For part \ref{it:dual-test}, by \eqref{eq:gap-maxmin}, $\beta_i(a)\ge s$ if and only if $\KL{\nu}{E_i}-s\,h_j(\nu)\ge0$ for every $j\in\Theta_a$ and every $\nu$. Fix $j$, and let $\Omega$ be the set of weights on $\Theta\setminus\Theta_a$. Since $-h_j(\nu)=\max_{\omega\in\Omega}(-\sum_k\omega_k\E_\nu\hl_{jk})$, the condition for $j$ is
\[
 \min_\nu\max_{\omega\in\Omega}\Bigl\{\KL{\nu}{E_i}-s\sum_{k\notin\Theta_a}\omega_k\,\E_\nu\hl_{jk}\Bigr\}\ge0.
\]
The expression in braces is convex and continuous in $\nu$ and linear in $\omega$, and both sets are compact and convex, so by Sion's minimax theorem the minimum and the maximum can be exchanged. By \eqref{eq:gibbs}, the inner minimum is then $-\log$ of the left side of \eqref{eq:dual-test}, and the condition holds if and only if \eqref{eq:dual-test} holds for some $\omega\in\Omega$.
\end{proof}

Let $C_0:=\log(2K\max_{j,k}\mu_j/\mu_k)$. For every $a\in\cA^*$, $n\ge0$, and $\varepsilon\in(0,1/2]$,
\begin{align}
 &\text{if }\pi_n(\Theta_a)\ge1-\varepsilon,\text{ then }\min_{k\notin\Theta_a}\hS_{jk}(n)\ge\log(1/\varepsilon)-C_0\text{ for some }j\in\Theta_a;\label{eq:conf-to-evidence}\\
 &\text{if }\min_{k\notin\Theta_a}\hS_{jk}(n)\ge\log(1/\varepsilon)+C_0\text{ for some }j\in\Theta_a,\text{ then }\pi_n(\Theta_a)\ge1-\varepsilon.\label{eq:evidence-to-conf}
\end{align}
For \eqref{eq:conf-to-evidence}, take $j\in\Theta_a$ with $\pi_n(j)\ge1/(2K)$; every $k\notin\Theta_a$ has $\pi_n(k)\le\varepsilon$, and $\pi_n(j)/\pi_n(k)=(\mu_j/\mu_k)e^{\hS_{jk}(n)}$. For \eqref{eq:evidence-to-conf}, the same identity gives $\pi_n(k)\le\varepsilon/(2K)$ for every $k\notin\Theta_a$.

The next lemma bounds the probability $p_{ia}(\varepsilon)$ of \Cref{subsec:false} uniformly in $\varepsilon$. The proofs of \Cref{prop:false} and \Cref{lem:components} use it.

\begin{lemma}[Upper bound]\label{lem:upper}
Let $i$ be a state and $a\in\cA^*$ an action with $\Gamma_a(E_i)<0$. There is a constant $C$ such that $p_{ia}(\varepsilon)\le C\varepsilon^{\beta_i(a)}$ for every $\varepsilon\in(0,1)$.
\end{lemma}

\begin{proof}[Proof of \Cref{lem:upper}]
Write $\beta_i:=\beta_i(a)$, which is positive by \Cref{lem:dual}\ref{it:dual-attained}. By \Cref{lem:dual}\ref{it:dual-test}, for each $j\in\Theta_a$ there are weights $\omega^j$ that satisfy \eqref{eq:dual-test} with $s=\beta_i$. Then $M_j(n):=\exp(\beta_i\sum_k\omega^j_k\hS_{jk}(n))$ is a nonnegative supermartingale in state $i$ with $M_j(0)=1$, and Ville's inequality gives $\Prob_i(\sup_nM_j(n)\ge y)\le1/y$ for every $y>0$. If $\pi_n(\Theta_a)\ge1-\varepsilon$ with $\varepsilon\le1/2$, then by \eqref{eq:conf-to-evidence} $M_j(n)\ge e^{-\beta_iC_0}\varepsilon^{-\beta_i}$ for some $j\in\Theta_a$. Summing over $j$ gives $p_{ia}(\varepsilon)\le Ke^{\beta_iC_0}\varepsilon^{\beta_i}$. For $\varepsilon\in(1/2,1)$, $p_{ia}(\varepsilon)\le1\le2^{\beta_i}\varepsilon^{\beta_i}$.
\end{proof}

\begin{proof}[Proof of \Cref{prop:false}]
By \Cref{lem:upper}, $\liminf_{\varepsilon\to0}\log p_{ia}(\varepsilon)/\log\varepsilon\ge\beta_i(a)$. For the reverse inequality, fix a distribution $\nu$ with $g:=\Gamma_a(\nu)>0$, a state $j\in\Theta_a$ with $h_j(\nu)=g$, and $\eta>0$. Let $n_\varepsilon:=\lceil(1+\eta)(\log(1/\varepsilon)+C_0)/g\rceil$, and let $\Prob_\nu$ be the probability when the observations are drawn independently from $\nu$. Let $A_1$ be the event that $\min_{k\notin\Theta_a}\hS_{jk}(n_\varepsilon)\ge\log(1/\varepsilon)+C_0$, and $A_2$ the event that $\sum_{t\le n_\varepsilon}\log(\nu(X_t)/E_i(X_t))\le n_\varepsilon(\KL{\nu}{E_i}+\eta)$. Under $\Prob_\nu$, each $\hS_{jk}$ with $k\notin\Theta_a$ has increments with mean at least $g$, and the sum in $A_2$ has increments with mean $\KL{\nu}{E_i}$, so the law of large numbers gives $\Prob_\nu(A_1\cap A_2)\to1$ as $\varepsilon\to0$. By \eqref{eq:evidence-to-conf}, $\pi_{n_\varepsilon}(\Theta_a)\ge1-\varepsilon$ on $A_1$. Because $E_i$ has full support, a change of measure gives
\[
 p_{ia}(\varepsilon)\ge\Prob_i(A_1\cap A_2)\ge e^{-n_\varepsilon(\KL{\nu}{E_i}+\eta)}\,\Prob_\nu(A_1\cap A_2).
\]
Taking logarithms, dividing by $\log\varepsilon<0$, and letting $\varepsilon\to0$ and then $\eta\to0$ gives
\[
 \limsup_{\varepsilon\to0}\frac{\log p_{ia}(\varepsilon)}{\log\varepsilon}\le\frac{\KL{\nu}{E_i}}{g}.
\]
Minimizing over $\nu$ proves the limit.
\end{proof}

The next lemma gives the expected number of observations and the probability of each wrong action in each state. \Cref{thm:welfare} follows from it.

\begin{lemma}[Sampling time and mistakes]\label{lem:components}
Suppose that \Cref{ass:consistency} holds. For every state $i$ and every action $a\in\cA^*\setminus\{a_i\}$, as $c\to0$,
\[
 \E_i\hT_c=\frac{\log(1/c)}{\delta_i}\bigl(1+o(1)\bigr),\qquad \Prob_i(\ha_c=a)=c^{\beta_i(a)+o(1)},
\]
and there is a constant $C$ such that $\Prob_i(\ha_c=a)\le Cc^{\beta_i(a)}$ for every sufficiently small $c$.
\end{lemma}

\begin{proof}[Proof of \Cref{lem:components}]
Fix a state $i$. By \Cref{ass:consistency} and \eqref{eq:gap}, $\Gamma_a(E_i)<0$ for every $a\in\cA^*\setminus\{a_i\}$, so \Cref{lem:upper} and \Cref{prop:false} apply to each such action. Let $c$ be small enough for \Cref{lem:confidence} and for $\alpha_2c\le1/2$. The proof has three steps: an upper bound and a lower bound on the probability of each wrong action, and the expected stopping time.

\emph{Step 1: $\Prob_i(\ha_c=a)\le Cc^{\beta_i(a)}$ for $a\in\cA^*\setminus\{a_i\}$.} By \Cref{lem:confidence}\ref{it:conf-need}, the agent takes $a$ only if $\pi_n(\Theta_a)\ge1-\alpha_2c$ for some $n$. \Cref{lem:upper} bounds the probability of this event by a constant multiple of $(\alpha_2c)^{\beta_i(a)}$.

\emph{Step 2: $\Prob_i(\ha_c=a)\ge c^{\beta_i(a)+o(1)}$ for $a\in\cA^*\setminus\{a_i\}$.} Fix $\nu$, $g$, $j$, and $\eta$ as in the proof of \Cref{prop:false}, let $\varepsilon:=\alpha_1c$, and define $n_\varepsilon$, $A_1$, and $A_2$ as there. On $A_1$, $\pi_{n_\varepsilon}(\Theta_a)\ge1-\alpha_1c$, so by \Cref{lem:confidence}\ref{it:conf-stop} the agent has stopped by time $n_\varepsilon$, and she takes $a$ if she stops at that time. Suppose that she stops at a time $m<n_\varepsilon$ and takes an action $b\ne a$. By \Cref{lem:confidence}\ref{it:conf-need}, $b\in\cA^*$ and $\pi_m(\Theta_b)\ge1-\alpha_2c$, so by \eqref{eq:conf-to-evidence} there is a state $k\in\Theta_b$ with $\hS_{kj}(m)\ge\varphi-\log\alpha_2-C_0$. Let $A_3$ be the event that $\hS_{kj}(m)<\varphi-\log\alpha_2-C_0$ for every $k\notin\Theta_a$ and every $m<n_\varepsilon$. On $A_1\cap A_3$ the agent takes $a$. Under $\Prob_\nu$, each $\hS_{kj}$ with $k\notin\Theta_a$ has increments with mean at most $-g$, so its supremum over time is finite almost surely, and $\Prob_\nu(A_3)\to1$ as $c\to0$. The change of measure in the proof of \Cref{prop:false} gives
\[
 \Prob_i(\ha_c=a)\ge e^{-n_\varepsilon(\KL{\nu}{E_i}+\eta)}\,\Prob_\nu(A_1\cap A_2\cap A_3),
\]
and the same limits as there give $\limsup_{c\to0}\log\Prob_i(\ha_c=a)/\log c\le\beta_i(a)$.

\emph{Step 3: $\E_i\hT_c=(\varphi/\delta_i)(1+o(1))$.} For every $a\in\cA^*$ and every $n$, the posterior odds of $\Theta_a$ satisfy
\begin{equation}\label{eq:odds}
 \Bigl|\log\frac{\pi_n(\Theta_a)}{1-\pi_n(\Theta_a)}-n\,\Gamma_a(\hat\nu_n)\Bigr|\le C_1:=\log\bigl(1/\min_j\mu_j\bigr),
\end{equation}
because $\pi_n(\Theta_a)$ and $1-\pi_n(\Theta_a)$ are proportional to sums of the terms $\mu_j\exp(n\E_{\hat\nu_n}\log\hE_j)$ over $j\in\Theta_a$ and over $j\notin\Theta_a$, and each sum lies between its largest exponential multiplied by $\min_j\mu_j$ and its largest exponential. Fix $\eta\in(0,\delta_i)$ and a sequence of observations along which $\hat\nu_n\to E_i$, which has probability one in state $i$. Since $\Gamma_{a_i}$ is continuous, there is $n_0$ with $|\Gamma_{a_i}(\hat\nu_n)-\delta_i|<\eta$ for every $n\ge n_0$. For every fixed $n$, the beliefs $\pi_0,\ldots,\pi_n$ have full support, so by \Cref{lem:confidence}\ref{it:conf-need} the agent does not stop by time $n$ when $c$ is small; hence $\hT_c\to\infty$ as $c\to0$. For $c$ small, the agent therefore stops at a time at which the odds of $\Theta_{a_i}$ exceed one by \eqref{eq:odds}, she takes $a_i$, and $\pi_{\hT_c}(\Theta_{a_i})\ge1-\alpha_2c$ by \Cref{lem:confidence}\ref{it:conf-need}. With \eqref{eq:odds}, this gives $\hT_c(\delta_i+\eta)\ge\varphi-\log(2\alpha_2)-C_1$. By \Cref{lem:confidence}\ref{it:conf-stop} and \eqref{eq:odds}, the agent has stopped by the first time $n\ge n_0$ with $n(\delta_i-\eta)\ge\varphi+\log(1/\alpha_1)+C_1$. Letting $c\to0$ and then $\eta\to0$ shows that $\hT_c/\varphi\to1/\delta_i$ almost surely in state $i$.

For the means, take $j\in\Theta_{a_i}$ with $h_j(E_i)=\delta_i$, and let $\bar n_c:=2(\varphi+\log(1/\alpha_1)+C_0)/\delta_i$. For $n>\bar n_c$, \Cref{lem:confidence}\ref{it:conf-stop} and \eqref{eq:evidence-to-conf} show that $\hT_c>n$ only if $\hS_{jk}(n)<n\delta_i/2$ for some $k\notin\Theta_{a_i}$. The increments of $\hS_{jk}$ are bounded by $\bar\lambda$ and have mean at least $\delta_i$ in state $i$, so Hoeffding's inequality gives $\Prob_i(\hT_c>n)\le K\exp(-n\delta_i^2/(8\bar\lambda^2))$ for $n>\bar n_c$. Hence $\E_i(\hT_c-\bar n_c)^+$ is bounded uniformly in $c$. Since $\min\{\hT_c,\bar n_c\}/\varphi$ is bounded and converges to $1/\delta_i$ almost surely, bounded convergence gives $\E_i\hT_c/\varphi\to1/\delta_i$.
\end{proof}

\begin{proof}[Proof of \Cref{thm:welfare}]
By \Cref{lem:confidence}\ref{it:conf-need}, the agent takes an action in $\cA^*$, so by \eqref{eq:loss}
\[
 R_c(\hE)=c\sum_i\mu_i\E_i\hT_c+\sum_i\mu_i\sum_{a\in\cA^*\setminus\{a_i\}}\ell(a,i)\,\Prob_i(\ha_c=a).
\]
By \Cref{lem:components}, the first term is $H\,c\,\varphi(1+o(1))$. Each loss $\ell(a,i)$ in the second term is positive, so by the same lemma the second term is $c^{\beta+o(1)}$ and at most a constant multiple of $c^\beta$. If $\beta<1$, the second term dominates. If $\beta\ge1$, it is $O(c)$, which is $o(c\,\varphi)$.
\end{proof}

\begin{proof}[Proof of \Cref{cor:ranking}]
By \eqref{eq:welfare}, $R_c(\hE)=c^{\min\{1,\beta(\hE)\}+o(1)}$ for every $\hE$ that satisfies \Cref{ass:consistency}, which gives part \ref{it:rank-exp}, and part \ref{it:rank-coef} follows from \eqref{eq:welfare} by division.
\end{proof}

\begin{proof}[Proof of \Cref{prop:criterion}]
The equivalence is \Cref{lem:dual}\ref{it:dual-test} with $s=1$, applied to every state $i$ and every action $a\in\cA^*\setminus\{a_i\}$.
\end{proof}

\begin{proof}[Proof of \Cref{cor:correct}]
Let $\hE=E$. For every state $i$, every action $a\in\cA^*\setminus\{a_i\}$, and every state $j\in\Theta_a$, the weights that put probability one on state $i$, which lies outside $\Theta_a$, satisfy \eqref{eq:criterion}, because $\E_i[E_j(X_1)/E_i(X_1)]=1$. Hence $\beta\ge1$ by \Cref{prop:criterion}. To see that $\beta\le1$, take $a\in\cA^*$ and $j\in\Theta_a$, and let $i$ minimize $\KL{E_j}{E_k}$ over $k\notin\Theta_a$. Then $a\ne a_i$ and $\Gamma_a(E_j)=\KL{E_j}{E_i}>0$, so $\nu=E_j$ in \eqref{eq:exponent} gives $\beta_i(a)\le1$. The loss follows from \Cref{thm:welfare} with $\delta_i=\min_{k\notin\Theta_{a_i}}I_{ik}(E)$.
\end{proof}

\begin{proof}[Proof of \Cref{prop:scale}]
The posterior odds of the recalibrated beliefs are $\pi^\tau_n(j)/\pi^\tau_n(k)=(\mu_j/\mu_k)e^{\tau\hS_{jk}(n)}$. The proofs of \Cref{lem:dual}, \Cref{lem:upper}, \Cref{prop:false}, \Cref{lem:components}, and \Cref{thm:welfare} use the perceived experiment only through the functions $\hl_{jk}$ and the inequality $h_j(\hE_j)>0$, and the agent's policy only through the two parts of \Cref{lem:confidence}. They therefore apply to the recalibrated agent with $\tau\hl_{jk}$ in place of $\hl_{jk}$. This replaces $\Gamma_a$ by $\tau\Gamma_a$, hence $\delta_i$ by $\tau\delta_i$, $\beta_i(a)$ by $\beta_i(a)/\tau$, and $H$ by $H/\tau$, and the claim is \eqref{eq:welfare} with these values.
\end{proof}
\section{Proofs for \texorpdfstring{Section~\ref{sec:reaction}}{Section 4}}\label{app:reaction}

Throughout this appendix $\Theta=\{0,1\}$, and for a state $i$ we write $j$ for the other state.

\begin{proof}[Proof of \Cref{prop:roots}]
Because $\hE_0$ and $\hE_1$ are distinct distributions with full support, $\hl_{ji}$ takes positive and negative values, each with positive probability in state $i$. Hence $\psi_i$ is strictly convex and $\psi_i(s)\to\infty$ as $s\to\infty$. Since $\psi_i(0)=0$ and $\psi_i'(0)=\E_i\hl_{ji}(X_1)=-\delta_i<0$, $\psi_i$ has a unique positive root $\beta_i$, and $\psi_i(s)\le0$ if and only if $s\le\beta_i$. The case $s=1$ is the test \eqref{eq:test}. By \Cref{lem:dual}\ref{it:dual-test}, in which the only weight is one, the exponent of the wrong action in state $i$ is at least $s$ if and only if $\psi_i(s)\le0$, so it equals $\beta_i$.

Fix a state $i$, and let $c$ be small enough for \Cref{lem:confidence} and \Cref{lem:overshoot} and for $\alpha_2c<\min_k\mu_k$, so that the agent takes at least one observation by \Cref{lem:confidence}\ref{it:conf-need}. By \Cref{lem:components}, $\E_i\hT_c<\infty$. Since $\pi_n(j)/\pi_n(i)=(\mu_j/\mu_i)e^{\hS_{ji}(n)}$, \Cref{lem:confidence} and \Cref{lem:overshoot} give a constant $C$ such that $|\hS_{ji}(n)|\le\varphi+C$ for $n<\hT_c$, $|\hS_{ji}(\hT_c)-\varphi|\le C$ if $\ha_c=a_j$, and $|\hS_{ji}(\hT_c)+\varphi|\le C$ if $\ha_c=a_i$. Because $\psi_i(\beta_i)=0$, $\exp(\beta_i\hS_{ji}(n))$ is a martingale in state $i$, and it is bounded up to time $\hT_c$. Optional stopping gives
\[
 1=\E_i\bigl[e^{\beta_i\hS_{ji}(\hT_c)}\bigr],\qquad\text{so}\qquad e^{-\beta_iC}c^{-\beta_i}\,\Prob_i(\ha_c=a_j)\le1\le e^{\beta_iC}c^{-\beta_i}\,\Prob_i(\ha_c=a_j)+e^{\beta_iC}c^{\beta_i}.
\]
Hence $\Prob_i(\ha_c=a_j)\asymp c^{\beta_i}$, and $\ha_c\ne a_i$ only if $\ha_c=a_j$ by \Cref{lem:confidence}\ref{it:conf-need}.
\end{proof}

\begin{proof}[Proof of \Cref{thm:power}]
Let $\hl_{10}=\gamma\lambda_{10}$. Then $\delta_i=\gamma\,\E_i\lambda_{ij}(X_1)=\gamma I_{ij}(E)>0$. The function $\psi_i(s)=\log\E_i[(E_j(X_1)/E_i(X_1))^{\gamma s}]$ vanishes at $s=1/\gamma$, so $\beta_i=1/\gamma$. If $\gamma\le1$, \Cref{thm:welfare} gives the loss, with $H(\hE)=H(E)/\gamma$. If $\gamma>1$, the probability of a mistake is of order $c^{1/\gamma}$ in each state by \Cref{prop:roots}, and the sampling costs are of order $c\log(1/c)$ by \Cref{lem:components}, so $R_c(\hE)\asymp c^{1/\gamma}$ by \eqref{eq:loss}.
\end{proof}

\begin{proof}[Proof of \Cref{prop:efficiency}]
Write $\beta:=\beta(\hE)$. Since $\beta\le\beta_j$, $\psi_j(\beta)\le0$ in each state $j$. For each state $i$, Jensen's inequality gives
\[
 \beta\delta_i-I_{ij}(E)=\E_i\Bigl[\log\frac{\hE_i(X_1)^\beta E_j(X_1)}{\hE_j(X_1)^\beta E_i(X_1)}\Bigr]\le\log\E_j\Bigl[\Bigl(\frac{\hE_i(X_1)}{\hE_j(X_1)}\Bigr)^{\beta}\Bigr]=\psi_j(\beta)\le0.
\]
Equality in the first inequality requires that $\beta\hl_{10}-\lambda_{10}$ be constant, and equality in both requires that the constant be zero. Hence $H(\hE)/\beta=\sum_i\mu_i/(\beta\delta_i)\ge H(E)$, with equality if and only if $\beta\hl_{10}=\lambda_{10}$. If $\beta\hl_{10}=\lambda_{10}$, then $\hE$ is a Phillips--Edwards bias with power $1/\beta$. Conversely, a Phillips--Edwards bias with power $\gamma$ has $\beta=1/\gamma$ by the proof of \Cref{thm:power}, so $\beta\hl_{10}=\lambda_{10}$.
\end{proof}

\section{Proofs for \texorpdfstring{Sections~\ref{sec:cn} to~\ref{sec:caution}}{Sections 5 to 7}}\label{app:applications}

\subsection{Correlation neglect}

Throughout this subsection, $\psi_i$ is the function of \Cref{subsec:roots} for the agent who uses one report, and $\psi^\otimes_i$ is the function for the agent with correlation neglect. For the agent who uses one report, $\hl_{ji}(x)=\log r_i(x^1)$, because $N$ cancels. Hence $\delta_i=I_{ij}(G)>0$ and $\psi_i(s)=\log\sum_yG_i(y)r_i(y)^s$, which is the function of a correctly specified agent who observes one report. In particular, $\psi_i(1)=0$, so $\beta_i=1$. For the agent with correlation neglect, $\hl_{ji}(x)=\log r_i(x^1)+\log r_i(x^2)$, so $\delta_i=2I_{ij}(G)$ and $\psi^\otimes_i(s)=\log\E_i[(r_i(X^1)r_i(X^2))^s]$. Both agents satisfy \Cref{ass:consistency}, and $H(G\otimes G)=H(G\otimes N)/2$.

\begin{proof}[Proof of \Cref{thm:cn}]
Since $\E_ir_i(X^1)=\E_ir_i(X^2)=1$, $e^{\psi^\otimes_i(1)}=1+\Cov_i(r_i(X^1),r_i(X^2))$. By \eqref{eq:test}, the agent with correlation neglect is in the sampling regime if and only if both covariances are nonpositive. The agent who uses one report is in the sampling regime, and the claim follows from \Cref{cor:ranking}.
\end{proof}

\begin{proof}[Proof of \Cref{prop:half}]
Because $E_i$ has full support on $\mathcal Y\times\mathcal Y$ and $r_i$ is not constant, $r_i(X^1)$ and $r_i(X^2)$ are not proportional, and the Cauchy--Schwarz inequality is strict:
\[
 e^{\psi^\otimes_i(1/2)}=\E_i\bigl[r_i(X^1)^{1/2}r_i(X^2)^{1/2}\bigr]<\bigl(\E_ir_i(X^1)\,\E_ir_i(X^2)\bigr)^{1/2}=1.
\]
Hence the root of $\psi^\otimes_i$ exceeds $1/2$ in each state, and $\beta(G\otimes G)>1/2$ by \Cref{prop:roots}. By \Cref{prop:scale}, the loss of the agent recalibrated with $\tau\le\beta(G\otimes G)$ is $(H(G\otimes N)/(2\tau))\,c\log(1/c)(1+o(1))$, and $R_c(G\otimes N)=H(G\otimes N)\,c\log(1/c)(1+o(1))$ by \Cref{thm:welfare}.
\end{proof}

The next lemma shows that no multiplier above $1/2$ keeps the agent with correlation neglect in the sampling regime whatever the correlation.

\begin{lemma}[Multipliers above one half]\label{lem:half}
Fix the marginal distributions $G_0$ and $G_1$, and let $\tau>1/2$. There is a joint distribution of the reports in each state, with full support and marginal distributions $G_i$, under which the agent with correlation neglect recalibrated with $\tau$ is in the mistake regime.
\end{lemma}

\begin{proof}[Proof of \Cref{lem:half}]
For $\rho\in(0,1)$, let the second report repeat the first with probability $\rho$ and be an independent draw from $G_i$ otherwise. This joint distribution has full support and marginal distributions $G_i$. Then $e^{\psi^\otimes_i(\tau)}=(1-\rho)(\sum_yG_i(y)r_i(y)^\tau)^2+\rho\sum_yG_i(y)r_i(y)^{2\tau}$, which converges to $\sum_yG_i(y)r_i(y)^{2\tau}$ as $\rho\to1$. This limit exceeds one, because $s\mapsto\sum_yG_i(y)r_i(y)^s$ is strictly convex and equals one at $s=0$ and $s=1$. Hence for $\rho$ close to one the root of $\psi^\otimes_i$ is below $\tau$, and the exponent of the recalibrated agent, which is this root divided by $\tau$, is below one.
\end{proof}

The next lemma gives the exact losses in \Cref{tab:example} and \Cref{tab:finite}.

\begin{lemma}[Symmetric counts]\label{lem:boundary}
Let $\Theta=\{0,1\}$ with equal prior probabilities, two actions, and a loss of one from the wrong action. Suppose that each observation moves an integer count $D_n$, with $D_0=0$, by one step toward the true state with probability $q_+$, by one step away from it with probability $q_-$, and leaves it unchanged otherwise, where $q_+>q_->0$. Let $r:=q_+/q_-$ and $d:=q_+-q_-$.
\begin{enumerate}[label=\textup{(\roman*)}]
\item\label{it:bd-loss} For $m\ge1$, the policy that stops the first time $|D_n|=m$ and takes the action of the state that the count favors has loss
\[
 F_m(c;r,d):=e_m+\frac{c\,m}{d}\bigl(1-2e_m\bigr),\qquad e_m:=\frac{1}{1+r^m}.
\]
Stopping at once has loss $F_0(c;r,d):=1/2$.
\item\label{it:bd-opt} Suppose that the agent's belief depends on the observations only through the count and that she perceives the probabilities $\hat q_+>\hat q_->0$, with $\hat r:=\hat q_+/\hat q_-$ and $\hat d:=\hat q_+-\hat q_-$. Then she stops the first time $|D_n|=\hat m$, where $\hat m$ is the smallest integer $m\ge0$ with
\[
 c\ge\frac{\hat d}{2m+1+(\hat r^{\,m+1}-\hat r^{\,-m})/(\hat r-1)}.
\]
\end{enumerate}
\end{lemma}

\begin{proof}[Proof of \Cref{lem:boundary}]
\emph{Part \ref{it:bd-loss}.} Let $D^*_n$ be the count in the direction of the true state and $T$ the stopping time. Since $q_+r^{-1}+q_-r+1-q_+-q_-=1$, $r^{-D^*_n}$ is a martingale, and it is bounded up to $T$. Optional stopping gives $1=(1-e)r^{-m}+e\,r^m$, where $e$ is the probability that the count favors the wrong state at $T$, so $e=e_m$. Wald's identity gives $d\,\E T=m(1-2e_m)$.

\emph{Part \ref{it:bd-opt}.} The agent's belief in state $1$ is $\hat r^{D_n}/(1+\hat r^{D_n})$. By \Cref{lem:dp}, she stops the first time her belief $\pi$ satisfies $\hat V_c(\pi)=G(\pi)$. The function $\hat V_c$ is concave in $\pi$, as an infimum of functions that are linear in $\pi$, it is symmetric in the two states, and $\hat V_c\le G$. On each side of $\pi(1)=1/2$, $G$ is linear and equals $\hat V_c$ at the degenerate belief, so the set of beliefs at which $\hat V_c=G$ consists of an interval at each end, and the two intervals are symmetric. Hence the agent stops the first time $|D_n|=\hat m$ for some integer $\hat m\ge0$, and $\hat m$ minimizes her perceived loss $F_m(c;\hat r,\hat d)$ by part \ref{it:bd-loss}. With $t_m:=1-2e_m=(\hat r^m-1)/(\hat r^m+1)$,
\[
 F_{m+1}-F_m=-\frac{t_{m+1}-t_m}{2}+\frac c{\hat d}\bigl(t_{m+1}+m(t_{m+1}-t_m)\bigr),
\]
which has the sign of $c-c_m$, where $c_m$ is the right side of the inequality in the statement, by substituting $t_m$. Since $c_m$ is strictly decreasing in $m$, $F_m$ is minimized at the smallest $m$ with $c\ge c_m$, and this is the boundary of the agent, who stops the first time stopping is optimal.
\end{proof}

In \Cref{subsec:example} and \Cref{ex:finite}, let $D_n$ be the number of first reports for state $1$ minus the number for state $0$ for the agent who uses one report. She perceives the true probabilities, with $r=3$ and $d=1/2$. For the agent with correlation neglect, let $D_n$ be the number of pairs in which both reports are for state $1$ minus the number in which both are for state $0$. A pair of different reports does not change her belief. She perceives $\hat r=9$ and $\hat d=1/2$, and the true values are $r=(9+3\rho)/(1+3\rho)$ and $d=1/2$. The losses in the tables are $F_{\hat m}(c;r,d)$ at the boundary $\hat m$ of each agent. The correctly specified agent of \Cref{tab:example} uses the same count as the agent with correlation neglect and perceives $\hat r=r$ and $\hat d=d$. For the agents of \Cref{subsec:power} with a common power $\gamma$ and a binary signal that matches the state with probability $0.8$, $D_n$ is the number of signals for state $1$ minus the number for state $0$, with $r=4$, $d=0.6$, $\hat r=4^{\gamma}$, and $\hat d=(\hat r-1)/(\hat r+1)$. The perceived evidence of the agent with correlation neglect is the true evidence of a pair multiplied by $\log9/\log r$. Her bias is therefore a Phillips--Edwards bias with this power, and $\beta=\log r/\log9$ by \Cref{thm:power}.

\subsection{Overprecision and underprecision}

\begin{proof}[Proof of \Cref{lem:bernoulli}]
For a distribution with probability $t$ of a success, the mean of $\hl_{10}$ is affine and increasing in $t$ and vanishes at $t=\hat t$. It equals $-\KL{\hE_0}{\hE_1}<0$ at $t=\hp_0$ and $\KL{\hE_1}{\hE_0}>0$ at $t=\hp_1$, so
\begin{equation}\label{eq:t-between}
 \hp_0<\hat t<\hp_1.
\end{equation}
It equals $-\delta_0$ at $t=p_0$ and $\delta_1$ at $t=p_1$, so both evidence rates are positive if and only if $p_0<\hat t<p_1$.

The left side of the first equation in \eqref{eq:endpoints} is
\[
 p_0\frac{\hp_1}{\hp_0}+(1-p_0)\frac{1-\hp_1}{1-\hp_0}-1=\frac{p_0\hp_1(1-\hp_0)+(1-p_0)(1-\hp_1)\hp_0-\hp_0(1-\hp_0)}{\hp_0(1-\hp_0)},
\]
and the numerator equals $(p_0-\hp_0)(\hp_1-\hp_0)$. The second equation follows by exchanging the states. By \eqref{eq:test}, $\beta_i\ge1$ if and only if the left side of the equation for state $i$ is nonpositive, which gives the claims about $\beta_0$ and $\beta_1$.
\end{proof}

The next lemma covers an agent who violates \Cref{ass:consistency}. The proofs of \Cref{thm:precision} and \Cref{cor:caution} use it.

\begin{lemma}[Without action consistency]\label{lem:wrong}
Let $\Theta=\{0,1\}$ with different optimal actions, and suppose that $\delta_i\le0$ for a state $i$. Then $\liminf_{c\to0}R_c(\hE)\ge\mu_i\,\ell(a_j,i)/2$, where $j$ is the other state.
\end{lemma}

\begin{proof}[Proof of \Cref{lem:wrong}]
Let $c$ be small enough for \Cref{lem:confidence}, which does not require \Cref{ass:consistency}. As in the proof of \Cref{prop:roots}, there is a constant $C$ such that $|\hS_{ij}(n)|\le\varphi+C$ before the agent stops, $\hS_{ij}(\hT_c)\ge\varphi-C$ if $\ha_c=a_i$, and $\hS_{ij}(\hT_c)\le-\varphi+C$ if $\ha_c=a_j$. The increments of $\hS_{ij}$ are bounded and not constant, so the time at which $|\hS_{ij}(n)|$ first exceeds $\varphi+C$ has a finite mean in state $i$, and so does $\hT_c$. If $\delta_i<0$, let $s>0$ be the root of $\E_i[e^{s\hl_{ij}(X_1)}]=1$. Optional stopping gives $1\ge e^{s(\varphi-C)}\,\Prob_i(\ha_c=a_i)$, so $\Prob_i(\ha_c=a_j)\to1$. If $\delta_i=0$, optional stopping gives $\E_i\hS_{ij}(\hT_c)=0$, so $(\varphi-C)\,\Prob_i(\ha_c=a_i)\le(\varphi+C+\bar\lambda)\,\Prob_i(\ha_c=a_j)$ and $\liminf_{c\to0}\Prob_i(\ha_c=a_j)\ge1/2$. In both cases the claim follows from \eqref{eq:loss}.
\end{proof}

The next lemma bounds the value of an observation. The discussion of \Cref{thm:precision} uses it.

\begin{lemma}[The value of one observation]\label{lem:onedraw}
In the setting of \Cref{sec:precision}, let there be two actions, each with a loss of one in the state in which it is not optimal. For every stopping policy and every prior, the agent's perceived expected loss from mistakes is at least $G(\mu)-\tfrac12(\hp_1-\hp_0)\,\hat\E_\mu T$. Hence, if $c\ge(\hp_1-\hp_0)/2$, the agent takes no observation.
\end{lemma}

\begin{proof}[Proof of \Cref{lem:onedraw}]
At a belief that assigns probability $\pi$ to state $1$, one observation lowers the expected loss of the best action by $\min\{\pi,1-\pi\}-\sum_x\min\{\pi\hE_1(x),(1-\pi)\hE_0(x)\}$. This difference is convex in $\pi$ on each of $[0,1/2]$ and $[1/2,1]$, vanishes at $\pi=0$ and $\pi=1$, and equals $(\hp_1-\hp_0)/2$ at $\pi=1/2$. Hence $G(\pi_n)+\tfrac12(\hp_1-\hp_0)\,n$ is a submartingale under $\hat\Prob_\mu$, and optional stopping for $T\wedge n$ and bounded convergence give the first claim. The perceived loss of a policy is therefore at least $G(\mu)+(c-\tfrac12(\hp_1-\hp_0))\,\hat\E_\mu T$, which gives the second.
\end{proof}

\begin{proof}[Proof of \Cref{thm:precision}]
An underprecise agent has $p_0<\hp_0<\hat t<\hp_1<p_1$ by \eqref{eq:t-between}, so she satisfies \Cref{ass:consistency} and is in the sampling regime by \Cref{lem:bernoulli}. An overprecise agent who satisfies \Cref{ass:consistency} has $\beta_0<1$ and $\beta_1<1$ by \Cref{lem:bernoulli}, and the loss of an overprecise agent who violates it does not converge to zero by \Cref{lem:wrong}. The claim follows from \Cref{cor:ranking} in the first case and from \Cref{thm:welfare} in the second.
\end{proof}

\subsection{Uncertainty about the signal structure}

The next lemma extends \Cref{thm:welfare} to cautious agents. The proof of \Cref{prop:caution} uses it.

\begin{lemma}[The welfare theorem for cautious agents]\label{lem:caution}
If $\delta_i>0$ for every state $i$, the conclusions of \Cref{lem:components} and \Cref{thm:welfare} hold for the cautious agent.
\end{lemma}

\begin{proof}[Proof of \Cref{lem:caution}]
The cautious agent solves the problem of \Cref{sec:model} with the pairs $(j,m)$ as states, the prior $(\mu_{jm})$, the perceived distributions $\hE^m_j$, and the payoff $u(a,j)$ in the pair $(j,m)$. \Cref{lem:dp}, \Cref{lem:confidence}, \Cref{lem:dual}, \Cref{lem:upper}, and \Cref{prop:false} and their proofs apply to this problem. The proofs of \Cref{lem:components} and \Cref{thm:welfare} use the true experiment only through the distribution $E_i$ of the observations in the true state $i$ and the agent's model only through these results, so they apply as well.
\end{proof}

\begin{proof}[Proof of \Cref{prop:caution}]
Let $\hE^{m^*}=E$, and let $i$ be a state and $a\in\cA^*\setminus\{a_i\}$. The pair $(i,m^*)$ lies outside the cell of $a$, so $\Gamma_a(\nu)\le\KL{\nu}{E_i}$ for every $\nu$, and $\beta_i(a)\ge1$ by \eqref{eq:exponent}. For the evidence rate, the second minimum in $\Gamma_{a_i}(E_i)$ is zero, attained at $(i,m^*)$, so $\delta_i$ is the first minimum. It is positive because $\hE^m_k\ne E_i$ whenever $a_k\ne a_i$. The loss follows from \Cref{lem:caution}.
\end{proof}

\begin{proof}[Proof of \Cref{cor:caution}]
By \Cref{prop:caution}, the loss of the cautious agent is of order $c\log(1/c)$. The loss of a dogmatic agent in the mistake regime is $c^{\beta+o(1)}$ with $\beta<1$ by \Cref{thm:welfare}.
\end{proof}

\paragraph{Calculations for \Cref{ex:ability}.}
\emph{Small costs.} The dogmatic agent has $\hat t=0.4636$, which lies between $0.25$ and $0.65$, so she satisfies \Cref{ass:consistency} by \Cref{lem:bernoulli}. Her functions
\[
 \psi_0(s)=\log\bigl(0.25\,(16/3)^s+0.75\,(4/17)^s\bigr)\quad\text{and}\quad\psi_1(s)=\log\bigl(0.65\,(3/16)^s+0.35\,(17/4)^s\bigr)
\]
have the roots $0.6038$ and $0.4947$. For the cautious agent, \Cref{prop:caution} gives
\[
 \delta_0=\KL{\Ber(0.25)}{\Ber(0.65)}=0.3327\quad\text{and}\quad\delta_1=\KL{\Ber(0.65)}{\Ber(0.45)}=0.0808,
\]
so $H=7.69$. An agent who knows the true probabilities has $\delta_1=\KL{\Ber(0.65)}{\Ber(0.25)}$ and $H=2.91$.

\emph{The losses in \Cref{tab:ability}.} The belief of each agent depends on the numbers of successes and failures. We solve her stopping problem by backward induction on these numbers with a finite horizon, long enough that she stops before it with probability one up to rounding error, and evaluate her policy under the true probabilities.

\emph{Other probabilities.} With the probabilities in the last paragraph of the example, the function $\psi_1(s)=\log(0.65\,(3/7)^s+0.35\,(7/3)^s)$ of the dogmatic agent has the root $\log(13/7)/\log(7/3)=0.7306$, and $\psi_0$ has the root $\log3/\log(7/3)=1.2966$. For the cautious agent, $\delta_1=\KL{\Ber(0.65)}{\Ber(0.60)}=0.0053$ and $H=95.99$. The dogmatic agent perceives a symmetric count with $\hat r=7/3$ and $\hat d=0.4$. \Cref{lem:boundary}\ref{it:bd-opt} gives her boundary $\hat m$, and her loss is the average of $F_{\hat m}(c;3,0.5)$ and $F_{\hat m}(c;13/7,0.3)$, the expressions of \Cref{lem:boundary}\ref{it:bd-loss} for the low and the high state. The loss of the cautious agent is computed by the same backward induction. Her loss is the larger of the two at every cost $10^{-k}$ with $1\le k\le13$ and the smaller for $k=14$, $15$, and $16$. At $c=10^{-4}$, $\hat m=10$ and the loss of the dogmatic agent is $36.9c$, and the loss of the cautious agent is $1904c$.

\section{Proofs for \texorpdfstring{Section~\ref{sec:fixed}}{Section 8}}\label{app:fixed}

Throughout this appendix $\Theta=\{0,1\}$, and for a state $i$ we write $j$ for the other state.

\begin{proof}[Proof of \Cref{lem:index}]
By the proof of \Cref{prop:roots}, $\psi_i$ is strictly convex with $\psi_i'(0)<0$ and a positive root, so it has a unique minimizer $s_i>0$. Let $\nu_i$ be the distribution proportional to $E_ie^{s_i\hl_{ji}}$. The first-order condition for $s_i$ is $\E_{\nu_i}\hl_{ji}=0$. By \eqref{eq:gibbs} with $f=s_i\hl_{ji}$, every $\nu$ with $\E_\nu\hl_{ji}=0$ has $\KL{\nu}{E_i}\ge-\psi_i(s_i)$, with equality for $\nu=\nu_i$.
\end{proof}

The next lemma gives the efficiency index in the setting of \Cref{sec:precision}. The discussion in \Cref{subsec:applications} and \Cref{prop:shape} in the Online Appendix use it.

\begin{lemma}[The efficiency index with Bernoulli observations]\label{lem:berindex}
In the setting of \Cref{sec:precision}, let $t^*$ be the value of $\hat t$ for a correctly specified agent. Under \Cref{ass:consistency},
\[
 w=\min\bigl\{\KL{\Ber(\hat t)}{\Ber(p_0)},\ \KL{\Ber(\hat t)}{\Ber(p_1)}\bigr\},
\]
which is increasing in $\hat t$ on $(p_0,t^*]$ and decreasing on $[t^*,p_1)$.
\end{lemma}

\begin{proof}[Proof of \Cref{lem:berindex}]
The only distribution $\nu$ with $\E_\nu\hl_{10}=0$ is $\Ber(\hat t)$, which gives the expression for $w$. On $(p_0,p_1)$, $\KL{\Ber(t)}{\Ber(p_0)}$ is increasing in $t$ and $\KL{\Ber(t)}{\Ber(p_1)}$ is decreasing. For every distribution $\nu$, $\KL{\nu}{E_1}=\KL{\nu}{E_0}-\E_\nu\lambda_{10}$, and $\E_\nu\lambda_{10}=0$ for $\nu=\Ber(t^*)$, so the two divergences are equal at $t=t^*$.
\end{proof}

The next lemma shows that the perceived experiments $\hF$ of \Cref{prop:opposite} exist.

\begin{lemma}[Existence]\label{lem:exists}
For every true experiment $E$ there is a perceived experiment $\hF$ that satisfies \Cref{ass:consistency}, has $\beta(\hF)>1$, and is not a Phillips--Edwards bias.
\end{lemma}

\begin{proof}[Proof of \Cref{lem:exists}]
The function $s\mapsto\log\sum_xE_1(x)^sE_0(x)^{1-s}$ is strictly convex and vanishes at $s=0$ and $s=1$. Fix $\gamma_0\in(0,1)$. The function $\gamma_0\lambda_{10}$ takes positive and negative values, and by this convexity it satisfies the strict inequalities
\[
 \E_0\bigl[\gamma_0\lambda_{10}(X_1)\bigr]<0<\E_1\bigl[\gamma_0\lambda_{10}(X_1)\bigr],\qquad\E_0\bigl[e^{\gamma_0\lambda_{10}(X_1)}\bigr]<1,\qquad\E_1\bigl[e^{-\gamma_0\lambda_{10}(X_1)}\bigr]<1.
\]
Let $f$ be a function on $\cX$ that is not a multiple of $\lambda_{10}$. For small $\epsilon>0$, the function $\gamma_0\lambda_{10}+\epsilon f$ takes positive and negative values, satisfies the same inequalities, and is not a multiple of $\lambda_{10}$. The sum $\sum_x\nu(x)e^{\gamma_0\lambda_{10}(x)+\epsilon f(x)}$ is continuous in the distribution $\nu$, exceeds one near the point mass at a point where the exponent is positive, and is below one near the point mass at a point where it is negative. Hence it equals one for some distribution $\hF_0$ with full support. Let $\hF_1:=\hF_0e^{\gamma_0\lambda_{10}+\epsilon f}$. The perceived experiment $\hF$ satisfies \Cref{ass:consistency}, has $\beta(\hF)>1$ by \eqref{eq:test}, and is not a Phillips--Edwards bias.
\end{proof}

\begin{proof}[Proof of \Cref{prop:opposite}]
By Proposition 3 of \citet{FII2024}, the efficiency index of $\hE$ is $\Ch(E)$ and that of $\hF$ is smaller, which gives the first limit. By \Cref{thm:welfare}, $R_c(\hF)$ is of order $c\log(1/c)$, and $R_c(\hE)\asymp c^{1/\gamma}$ by \Cref{thm:power}, which gives the second.
\end{proof}

\begin{proof}[Proof of \Cref{prop:imposed}]
Let $R_n:=\Rfix_n(\hE)$ and $L_c:=\min_{n\ge0}\{cn+R_n\}$. In each state $i$, $\psi_i(0)=0$ and $\psi_i'(0)<0$, so $w>0$ by \Cref{lem:index}. Fix $\varepsilon\in(0,1/2)$. Since $R_n=e^{-nw+o(n)}$ (\Cref{subsec:index}), there is an integer $n_0$ such that
\begin{equation}\label{eq:fixed-rate}
 e^{-nw(1+\varepsilon)}\le R_n\le e^{-nw(1-\varepsilon)}\qquad\text{for all }n\ge n_0.
\end{equation}

\emph{Upper bound.} Let $n_c$ be the smallest integer that is at least $\varphi/(w(1-\varepsilon)^2)$. For small $c$, $n_c\ge n_0$, and \eqref{eq:fixed-rate} gives $R_{n_c}\le e^{-\varphi/(1-\varepsilon)}=c^{1/(1-\varepsilon)}$. Hence
\[
 L_c\le cn_c+R_{n_c}\le\frac{c\varphi}{w(1-\varepsilon)^2}+c+c^{1/(1-\varepsilon)}.
\]

\emph{Lower bound.} For every $n$, $R_n>0$: every sequence of $n$ observations has positive probability in both states, and the action that the agent takes after it is not optimal in at least one state. Hence $\kappa:=\min_{n<n_0}R_n$ is positive. Take any $n$. If $n\ge(1-\varepsilon)\varphi/w$, then $cn+R_n\ge(1-\varepsilon)c\varphi/w$. If $n_0\le n<(1-\varepsilon)\varphi/w$, then $R_n\ge e^{-(1-\varepsilon^2)\varphi}=c^{1-\varepsilon^2}$ by \eqref{eq:fixed-rate}. If $n<n_0$, then $R_n\ge\kappa$. For small $c$, both $c^{1-\varepsilon^2}$ and $\kappa$ exceed the upper bound on $L_c$. Hence every minimizer $n$ satisfies $n\ge(1-\varepsilon)\varphi/w$, and $L_c\ge(1-\varepsilon)c\varphi/w$.

Because $\varepsilon$ is arbitrary, the two bounds give $L_c=(c\varphi/w)(1+o(1))$. Every minimizer $n$ also satisfies $cn\le L_c$, so it equals $(\varphi/w)(1+o(1))$, and $R_n\le L_c-cn=o(c\varphi)$.
\end{proof}

\paragraph{Calculations for \Cref{subsec:applications,subsec:imposed}.}
\emph{Correlation neglect.} In the notation of \Cref{app:applications}, the function $\psi_i$ of the agent who uses one report is that of a correctly specified agent who observes one report, so her index is $\Ch(G)$ by \Cref{lem:index}. The index of the agent with correlation neglect is $-\min_s\psi^\otimes_i(s)$ in each state. In the example of \Cref{subsec:example}, the two indices are $0.144$ and $0.189$.

\emph{Cautious agents.} For a frequency $t$ of successes, let $f(t)$ be the largest value of $t\log\hp+(1-t)\log(1-\hp)$ over the probabilities $\hp$ of a success that the cautious agent entertains for the high state, minus the largest value over those for the low state. After $n$ observations with frequency $t$, her log posterior odds of the high state differ from $nf(t)$ by at most a constant. Every probability for the high state exceeds every probability for the low state, so $f$ is increasing. For $t\in(0.45,0.65)$ the two maxima are attained at $0.65$ and $0.45$, so $f$ vanishes at the value $\hat t=0.5514$ of \Cref{sec:precision} for the perceived probabilities $(0.45,0.65)$. Her set contains the true probabilities, and no probability that she entertains for one state is the true probability in the other state, so Assumption 2 of \citet{FII2024} holds. By their Theorem 2, the ranking with a large fixed sample is determined by an efficiency index, which for this agent is the smaller divergence of $\Ber(\hat t)$ from the two true distributions, $\min\{\KL{\Ber(\hat t)}{\Ber(0.25)},\KL{\Ber(\hat t)}{\Ber(0.65)}\}=0.0206$. The dogmatic agent has $\hat t=0.4636$ and index $\KL{\Ber(\hat t)}{\Ber(0.65)}=0.0723$ by \Cref{lem:berindex}.

\emph{The best fixed sample size.} In the example of \Cref{subsec:example}, the agent with correlation neglect who has $n$ observations takes the action for the state with the larger count, and the agent who uses one report does the same with the counts of first reports. We compute the distribution of the difference between the two counts after $n$ observations under the true process, with each action taken with probability $1/2$ when the counts are equal, and minimize $cn+\Rfix_n$ over $n$.

\clearpage

\part*{Online Appendix}
\addcontentsline{toc}{part}{Online Appendix}
\setcounter{section}{0}
\setcounter{proposition}{0}
\setcounter{equation}{0}
\renewcommand{\thesection}{OA.\arabic{section}}
\renewcommand{\theproposition}{OA.\arabic{proposition}}
\renewcommand{\theequation}{OA.\arabic{equation}}

\section{Comparisons across Decision Problems}

The results of \Cref{sec:welfare} hold for a fixed decision problem. This section considers all decision problems on $\Theta$ that satisfy the assumptions of \Cref{subsec:setting}. Suppose that each state fits best under its own perceived distribution: $d_{ij}:=\E_i\hl_{ij}(X_1)>0$ for all states $i\ne j$. For $i\ne j$, let $\beta_{ij}$ be the positive root of $\E_i[e^{s\hl_{ji}(X_1)}]=1$, which exists and is unique by the argument for $\beta_i$ in \Cref{subsec:roots}.

\begin{proposition}[All decision problems]\label{prop:cuts}
\begin{enumerate}[label=\textup{(\roman*)}]
\item\label{it:cuts-rate} In every decision problem, $\delta_i=\min_{j\notin\Theta_{a_i}}d_{ij}$, and \Cref{ass:consistency} holds.
\item\label{it:cuts-exp} The smallest value of $\beta$ over all decision problems is $\min_{i\ne j}\beta_{ij}$.
\item\label{it:cuts-coef} For two such agents with perceived experiments $\hF$ and $\hG$, $H(\hF)\le H(\hG)$ in every decision problem and for every prior with full support if and only if $d_{ij}(\hF)\ge d_{ij}(\hG)$ for all states $i\ne j$.
\end{enumerate}
\end{proposition}

\begin{proof}[Proof of \Cref{prop:cuts}]
\emph{Part \ref{it:cuts-rate}.} By \eqref{eq:gap-maxmin}, $\delta_i=\max_{j\in\Theta_{a_i}}\min_{k\notin\Theta_{a_i}}\E_i\hl_{jk}(X_1)$. Since $\E_i\hl_{jk}(X_1)=d_{ik}-d_{ij}$ for $j\ne i$ and $d_{ij}>0$, the maximum is attained at $j=i$.

\emph{Part \ref{it:cuts-exp}.} Fix a decision problem, a state $i$, an action $a\in\cA^*\setminus\{a_i\}$, and a distribution $\nu$ with $\Gamma_a(\nu)>0$. Since $i\notin\Theta_a$, \eqref{eq:gap-maxmin} gives a state $j\in\Theta_a$ with $\E_\nu\hl_{ji}\ge\Gamma_a(\nu)$. By \eqref{eq:gibbs} with $f=\beta_{ij}\hl_{ji}$, $\KL{\nu}{E_i}\ge\beta_{ij}\E_\nu\hl_{ji}\ge\beta_{ij}\Gamma_a(\nu)$. Hence $\beta\ge\min_{i\ne j}\beta_{ij}$. For the reverse inequality, let $(i,j)$ attain $\min_{i\ne j}\beta_{ij}$ and consider a decision problem with two actions, one optimal in state $i$ only and the other, $a$, optimal in every other state. Then $\Gamma_a(\nu)=\max_{k\ne i}\E_\nu\hl_{ki}$. Let $\nu$ be the distribution proportional to $E_ie^{\beta_{ij}\hl_{ji}}$. Its mean of $\hl_{ji}$ is the derivative of $s\mapsto\log\E_i[e^{s\hl_{ji}(X_1)}]$ at its positive root, which is positive, and $\KL{\nu}{E_i}=\beta_{ij}\E_\nu\hl_{ji}$ by \eqref{eq:gibbs}. Hence $\beta_i(a)\le\KL{\nu}{E_i}/\Gamma_a(\nu)\le\beta_{ij}$.

\emph{Part \ref{it:cuts-coef}.} If $d_{ij}(\hF)\ge d_{ij}(\hG)$ for all $i\ne j$, part \ref{it:cuts-rate} gives $\delta_i(\hF)\ge\delta_i(\hG)$ in every decision problem. Conversely, fix $i\ne j$ and consider a decision problem with two actions, one optimal in state $j$ only. Then $\delta_i=d_{ij}$ by part \ref{it:cuts-rate}, and priors that put probability close to one on state $i$ give $1/d_{ij}(\hF)\le1/d_{ij}(\hG)$.
\end{proof}

Since $\beta_{ij}\ge1$ if and only if $\E_i[e^{\hl_{ji}(X_1)}]\le1$, part \ref{it:cuts-exp} shows that the agent is in the sampling regime in every decision problem if and only if $\E_i[\hE_j(X_1)/\hE_i(X_1)]\le1$ for all states $i\ne j$.

\section{Recalibrated Beliefs}

The next proposition says when the recalibrated beliefs of \Cref{subsec:criterion} are the beliefs of an agent with some perceived experiment.

\begin{proposition}[Recalibration and perceived experiments]\label{prop:implement}
Let $\tau>0$.
\begin{enumerate}[label=\textup{(\roman*)}]
\item\label{it:imp-cond} There is a perceived experiment whose beliefs coincide with the recalibrated beliefs $\pi^\tau_n$ after every sequence of observations if and only if there is a function $h:\cX\to(0,\infty)$ with $\sum_xh(x)\hE_i(x)^\tau=1$ for every state $i$.
\item\label{it:imp-two} If $\Theta=\{0,1\}$, then for every function $f$ on $\cX$ that takes positive and negative values there is a perceived experiment with $\hl_{10}=f$.
\item\label{it:imp-three} If $\cX=\{0,1\}$ and three states have different perceived probabilities of a success, the condition in part \ref{it:imp-cond} holds only for $\tau=1$.
\end{enumerate}
\end{proposition}

\begin{proof}[Proof of \Cref{prop:implement}]
\emph{Part \ref{it:imp-cond}.} The beliefs of a perceived experiment $\hE'$ coincide with $\pi^\tau_n$ after every sequence if and only if $\hE'_i(x)/\hE'_k(x)=(\hE_i(x)/\hE_k(x))^\tau$ for all states $i$ and $k$ and every $x$. This holds if and only if $\hE'_i=h\,\hE_i^\tau$ for a positive function $h$, and each $\hE'_i$ is then a distribution if and only if the stated sums equal one.

\emph{Part \ref{it:imp-two}.} The sum $\sum_x\nu(x)e^{f(x)}$ is continuous in the distribution $\nu$. It exceeds one when $\nu$ is close to the point mass at a point where $f$ is positive and is below one when $\nu$ is close to the point mass at a point where $f$ is negative. The distributions with full support form a connected set, so the sum equals one for some $\hE'_0$ with full support. Then $\hE'_1:=\hE'_0e^f$ is a distribution with full support, and $\hl_{10}=f$.

\emph{Part \ref{it:imp-three}.} The condition requires $h(1)\,y^\tau+h(0)(1-y)^\tau=1$ at three different values of $y\in(0,1)$. The left side is strictly convex in $y$ if $\tau>1$ and strictly concave if $\tau<1$, so it equals one at no more than two points.
\end{proof}

With two states, part \ref{it:imp-two} with $f=\tau\hl_{10}$ shows that the recalibrated beliefs are those of an agent with some perceived experiment, for every $\tau$. With $f=\gamma\lambda_{10}$ it shows that a Phillips--Edwards bias with power $\gamma$ exists for every $\gamma>0$.

\section{Bernoulli Observations}

This section uses the setting and the notation of \Cref{sec:precision}, and $t^*$ is the value of $\hat t$ for a correctly specified agent.

\begin{proposition}[Overestimating both probabilities]\label{prop:ability}
Suppose that $\hp_0>p_0$, $\hp_1>p_1$, and $\hat t<p_1$. Then \Cref{ass:consistency} holds and $\beta=\beta_1<1<\beta_0$. If a second agent perceives probabilities $\hp_0'\ge\hp_0$ and $\hp_1'\ge\hp_1$, with at least one strict inequality, then her loss divided by the loss of the first agent diverges as $c\to0$.
\end{proposition}

\begin{proof}[Proof of \Cref{prop:ability}]
By \eqref{eq:t-between}, $\hat t>\hp_0>p_0$, so \Cref{ass:consistency} holds by \Cref{lem:bernoulli}, and \eqref{eq:endpoints} and \eqref{eq:test} give $\beta_1<1<\beta_0$. The cutoff $\hat t$ is the average of the function $y\mapsto e^y/(1+e^y)$ over the interval from $\log(\hp_0/(1-\hp_0))$ to $\log(\hp_1/(1-\hp_1))$, so it is strictly increasing in $\hp_0$ and in $\hp_1$.

Let $\hat t'$ be the cutoff of the second agent. If $\hat t'\ge p_1$, her loss does not vanish by \Cref{lem:wrong}. Suppose that $\hat t'<p_1$. Along the segment from $(\hp_0,\hp_1)$ to $(\hp_0',\hp_1')$, the cutoff stays below $p_1$. It therefore suffices to show that $\beta_1$ is strictly decreasing in each of $\hp_0$ and $\hp_1$ on the set where $\hp_0>p_0$, $\hp_1>p_1$, and $\hat t<p_1$; the claim then follows from \Cref{cor:ranking}. On this set, $\beta_1$ is the positive root $s$ of
\[
 \Psi(s,\hp_0,\hp_1):=p_1\Bigl(\frac{\hp_0}{\hp_1}\Bigr)^s+(1-p_1)\Bigl(\frac{1-\hp_0}{1-\hp_1}\Bigr)^s-1,
\]
and $\partial\Psi/\partial s>0$ at the root by strict convexity. Let $\sigma:=\log(\hp_1(1-\hp_0))-\log(\hp_0(1-\hp_1))$. At the root, $q:=p_1(\hp_0/\hp_1)^s$ satisfies $q=(e^{s\sigma\hat t}-1)/(e^{s\sigma}-1)$, because $\Psi=0$ is the equation $p_1=(1-e^{-s\sigma\hat t})/(1-e^{-s\sigma})$. The right side is strictly decreasing in $s$, converges to $\hat t$ as $s\to0$, and equals $\hp_0$ at $s=1$. Since $s<1$, $\hp_0<q<\hat t<\hp_1$. Differentiating $\Psi$ gives
\[
 \frac{\partial\Psi}{\partial\hp_0}=\frac{s\,(q-\hp_0)}{\hp_0(1-\hp_0)}>0,\qquad\frac{\partial\Psi}{\partial\hp_1}=\frac{s\,(\hp_1-q)}{\hp_1(1-\hp_1)}>0,
\]
so the root is strictly decreasing in each perceived probability.
\end{proof}

For example, with $(p_0,p_1)=(0.30,0.70)$, an agent who adds $0.05$ to both probabilities has $\beta=0.72$, and an agent who adds $0.10$ has $\beta=0.43$.

Write the perceived evidence of an observation $x\in\{0,1\}$ as $\hl_{10}(x)=\sigma(x-\hat t)$, where $\sigma>0$ is the difference between the perceived evidence of a success and of a failure. Recalibration multiplies $\sigma$ by $\tau$ and leaves $\hat t$ unchanged. The evidence rates are $\delta_0=\sigma(\hat t-p_0)$ and $\delta_1=\sigma(p_1-\hat t)$. Let $\chi_p(y):=\log(1-p+pe^y)$.

\begin{proposition}[Recalibrated Bernoulli agents]\label{prop:shape}
Let $p_0<\hat t<p_1$, let $\sigma_0(\hat t)$ and $\sigma_1(\hat t)$ be the positive solutions of $\chi_{p_0}(\sigma_0)=\hat t\sigma_0$ and $\chi_{p_1}(-\sigma_1)=-\hat t\sigma_1$, and let $\bar\sigma(\hat t):=\min\{\sigma_0(\hat t),\sigma_1(\hat t)\}$.
\begin{enumerate}[label=\textup{(\roman*)}]
\item\label{it:shape-roots} $\beta_0=\sigma_0(\hat t)/\sigma$ and $\beta_1=\sigma_1(\hat t)/\sigma$.
\item\label{it:shape-rates} The products $\bar\sigma(\hat t)(\hat t-p_0)$ and $\bar\sigma(\hat t)(p_1-\hat t)$ are both strictly increasing in $\hat t$ on $(p_0,t^*]$ and strictly decreasing on $[t^*,p_1)$.
\end{enumerate}
\end{proposition}

By part \ref{it:shape-roots} and \Cref{prop:scale}, the best recalibration multiplies $\sigma$ by $\beta$, which gives $\bar\sigma(\hat t)$ in its place, and the products in part \ref{it:shape-rates} are then the evidence rates of the agent. Hence, of two agents with cutoffs on the same side of $t^*$, the one whose cutoff is closer to $t^*$ has the smaller loss at small costs after the best recalibration, for every prior. By \Cref{lem:berindex}, she also has the larger efficiency index.

\begin{proof}[Proof of \Cref{prop:shape}]
\emph{Part \ref{it:shape-roots}.} The equation $\psi_0(s)=0$ is $\chi_{p_0}(s\sigma)=\hat ts\sigma$, and $\psi_1(s)=0$ is $\chi_{p_1}(-s\sigma)=-\hat ts\sigma$. The function $\chi_p$ is strictly convex with $\chi_p(0)=0$ and $\chi_p'(0)=p$. Hence $\chi_{p_0}(y)/y$ is strictly increasing in $y>0$, from $p_0$ to $1$, and $-\chi_{p_1}(-y)/y$ is strictly decreasing, from $p_1$ to $0$. So $\sigma_0(\hat t)$ and $\sigma_1(\hat t)$ exist and are unique, $\sigma_0$ is strictly increasing in $\hat t$, and $\sigma_1$ is strictly decreasing.

\emph{Part \ref{it:shape-rates}.} A correctly specified agent has $\hat t=t^*$, $\sigma=\sigma^*:=\log(p_1(1-p_0))-\log(p_0(1-p_1))$, and $\beta_0=\beta_1=1$, so $\sigma_0(t^*)=\sigma_1(t^*)=\sigma^*$. Let $\hat t\ge t^*$. Then $\bar\sigma(\hat t)=\sigma_1(\hat t)\le\sigma^*$. Both factors of $\sigma_1(\hat t)(p_1-\hat t)$ are strictly decreasing in $\hat t$. By the definition of $\sigma_1$, $\sigma_1(\hat t)(\hat t-p_0)=-\chi_{p_1}(-\sigma_1)-p_0\sigma_1$, whose derivative with respect to $\sigma_1$ is $\chi_{p_1}'(-\sigma_1)-p_0$. A direct computation gives $\chi_{p_1}'(-\sigma^*)=p_0$, and $\chi_{p_1}'$ is strictly increasing, so the derivative is positive for $\sigma_1<\sigma^*$. Since $\sigma_1$ is strictly decreasing in $\hat t$, so is $\sigma_1(\hat t)(\hat t-p_0)$. The case $\hat t\le t^*$ is symmetric: exchange the two states and successes with failures.
\end{proof}

\section{Several Reports}

This section extends \Cref{prop:half} to $L\ge2$ reports with different marginal distributions. Each observation is a vector $(X^1,\ldots,X^L)$ of reports in $\mathcal Y$, with a joint distribution $E_i$ with full support on $\mathcal Y^L$ in state $i\in\{0,1\}$ and marginal distributions $G^1_i,\ldots,G^L_i$. An agent pools the reports: she treats them as independent draws from the average marginal $\bar G_i:=L^{-1}\sum_lG^l_i$, where $\bar G_0\ne\bar G_1$. Let $\bar r_i:=\bar G_j/\bar G_i$, where $j$ is the other state. Her perceived evidence is $\hl_{ji}(x)=\sum_l\log\bar r_i(x^l)$, so
\[
 \delta_i=-\sum_l\sum_yG^l_i(y)\log\bar r_i(y)=-L\sum_y\bar G_i(y)\log\bar r_i(y)=L\,I_{ij}(\bar G),
\]
and \Cref{ass:consistency} holds. By \eqref{eq:test}, she is in the sampling regime if and only if $\E_i[\prod_l\bar r_i(X^l)]\le1$ in both states.

\begin{proposition}[Pooled reports]\label{prop:pooled}
The agent who pools the reports has $\beta>1/L$. Recalibrated with $\tau=\beta$, her loss is strictly below that of a correctly specified agent who observes, at the same cost, one report drawn uniformly at random without its label, for every small $c$.
\end{proposition}

\begin{proof}[Proof of \Cref{prop:pooled}]
By the inequality between the geometric and the arithmetic mean, which is strict with positive probability,
\[
 \E_i\Bigl[\prod_l\bar r_i(X^l)^{1/L}\Bigr]<\E_i\Bigl[\frac1L\sum_l\bar r_i(X^l)\Bigr]=\sum_y\bar G_i(y)\bar r_i(y)=1,
\]
so $\psi_i(1/L)<0$ and $\beta_i>1/L$ in each state. The agent who observes one report without its label is correctly specified for the experiment $\bar G$, and her sampling coefficient is $\mu_0/I_{01}(\bar G)+\mu_1/I_{10}(\bar G)$. By \Cref{prop:scale}, the sampling coefficient of the recalibrated agent is this coefficient divided by $L\beta>1$.
\end{proof}

\end{document}